\RequirePackage[table, dvipsnames]{xcolor}
\documentclass{rsproca_new}
\jname{rspa}
\Journal{Proc R Soc A\ }

\usepackage{cancel}
\usepackage{mathtools, mathalfa, amssymb, amsmath, amsfonts, amsthm, bm}
\usepackage{graphicx}
\usepackage{animate}
\newwrite\animtimeline
\newcount\animpage
\newcommand{\clickanimation}[3]{%
    \immediate\openout\animtimeline=\jobname-#1.timeline
    \animpage=0
    \loop\ifnum\animpage<\numexpr#3-1\relax
        \immediate\write\animtimeline{::\the\animpage}%
        \advance\animpage by 1
    \repeat
    \immediate\write\animtimeline{:1:\the\animpage}%
    \immediate\write\animtimeline{:#2:0}%
    \immediate\closeout\animtimeline
    \animategraphics[width = \linewidth, timeline = \jobname-#1.timeline]{#2}{#1}{}{}%
}
\usepackage{tikz}
\usetikzlibrary{decorations.pathmorphing}
\usepackage{multirow}
\usepackage{framed}
\usepackage{aas_macros}

\usepackage{amsthm} %

\newcommand{\rmi}{\mathrm{i}}

\usepackage{appendix}
\usepackage{float}
\usepackage{subcaption}
\usepackage{algorithm}
\usepackage{algpseudocode}
\usepackage{circledsteps}
\pgfkeys{/csteps/fill color=yellow}

\usepackage{xurl}
\hypersetup{
    colorlinks = true,
    citecolor  = blue,
    linkcolor = blue,
    urlcolor  = blue,
    linkbordercolor = white
}

\graphicspath{{./figures/}}
\usepackage[bottom]{footmisc}

\usepackage{cleveref}

\makeatletter
\def\aiuse#1{{\vskip5.5pt\noindent \textcolor{jobcolor}{\fontsize{9}{11}\selectfont Declaration of AI Use.}\fontsize{8}{11}\selectfont\enskip #1}}
\makeatother

\titlehead{Research}

\begin{document}
    \title{A Farewell to Series: Computing Stokes Constants by Homotopy}

    \author{In\^{e}s Aniceto$^{1}$, Job Feldbrugge$^{2,3}$ and Christopher J. Howls$^{1}$}

    \address{$^{1}$Mathematical Sciences, University of Southampton, Highfield, Southampton, SO17 1BJ, United Kingdom\\
    $^{2}$Leung Center for Cosmology and Particle Astrophysics, National Taiwan University, No. 1, Sec. 4, Roosevelt Road, Taipei 10617, Taiwan\\
    $^{3}$Institute for Advanced Study, Princeton, USA}

    \subject{applied mathematics, mathematical physics, analysis}


    \corres{Job Feldbrugge\\
    \email{jobfeldbrugge@ntu.edu.tw}}

    \begin{abstract}
        Multidimensional integrals with integrands of the form $e^{\rmi k f(\bm{x})}$ are ubiquitously found in optics, quantum mechanics and quantum field theory.  The contributions from saddle points of $f$ to the asymptotic representations of these integrals are characterised by so-called adjacency relations and Stokes constants. As we smoothly deform the integral with $k$ (or other parameters), the Stokes constants govern when saddle points turn on and off. Moreover, when integrating over the entire real plane $\mathbb{R}^n$, the Stokes constants determine which saddle points are relevant, and so contribute to the asymptotic representation of the integral, and which are irrelevant, and so do not. However, finding the Stokes constants is generally computationally expensive, as the Borel--Pad\'e or hyperasymptotic methods
        require the evaluation of asymptotic series to high orders. In this paper, we propose a simple geometric algorithm to evaluate the Stokes constants between the saddle points of multidimensional exponential integrals with polynomial and rational exponents, without using the asymptotic expansions. Starting from a reference integral, we deform it into the integral of interest by homotopy continuation, and update the signed Stokes constants at the occurrence of higher-order Stokes phenomena.
    \end{abstract}

    \maketitle
    \section{Introduction}\label{sec:introduction}
    We consider here multidimensional exponential integrals of the form 
    \begin{align}
        \Psi = \left(\frac{k}{2\pi\rmi}\right)^{d/2} \int_C e^{\rmi k f(\bm{x})}\mathrm{d}\bm{x}\,,\label{eq:target}
    \end{align}
    with $\bm{x}=(x_1,x_2,\dots,x_d)$ over a $d$-dimensional integration contour $C \subset \mathbb{C}^d$.  The asymptotic parameter is $|k|\rightarrow +\infty$ with $k \in \mathbb{C}$. The exponent function $f:\mathbb{C}^d \to \mathbb{C}$ considered here is polynomial or rational and includes only simple saddle points with a non-vanishing Hessian at such points.
    
    Such integrals play a central role in both mathematics and theoretical physics. They arise naturally in problems of wave propagation in acoustics and optics \cite{Schneider:1992, Feldbrugge:2023b, Feldbrugge:2025PhRvD.111f3061B, Feldbrugge:2020arXiv200801154F}, laser physics \cite{Balian:1978, salieres:2001, Pisanty:2020, Milosevic:2024}, as well as in the Feynman path integral formulation of real-time quantum mechanics and quantum field theory \cite{Feynman:1948,Feynman:1965}.  
    
    Their study also lies at the intersection of analysis, geometry and catastrophe theory, revealing a rich mathematical structure. In recent decades, the saddle point analysis of these integrals has led to important developments in both resurgence \cite{Dingle:1973, Berry:1991, Howls:1997} and Picard--Lefschetz theory \cite{Pham1965FormulesDP, Fedoryuk:1977, Howls:1997, Delabaere:2002}.
    
    On the one hand, Picard--Lefschetz theory deforms the original integration domain $C$ into a sum of \textit{relevant} steepest descent manifolds $\mathcal{J}_j$ associated with the stationary points (saddle points) $\bm{x}_j$ of the exponent $f$. Along these descent manifolds, the integrand is non-oscillatory, aiding the evaluation and rigorous definition of these integrals. On the other hand, an asymptotic analysis expands the integral along each descent manifold as a power series in inverse powers of $k$, leading to a diverging asymptotic series associated with each saddle point. 
    
    The theory of resurgence, introduced by \'Ecalle for nonlinear differential and difference equations \cite{Ecalle:1981, Ecalle:1993}, describes how the asymptotic series about so-called \textit{adjacent} saddle points are related and how one may use Borel resummation, hyperasymptotics \cite{Berry:1990, Berry:1991, Daalhuis:1995, Daalhuis:1996, Howls:1997, Daalhuis:1998, Daalhuis:1998b}, or Borel--Pad\'e theory \cite{Aniceto:2018bis} to obtain better-than-exponentially-accurate approximations to the original integral. 
    
    When $d=1$, identification of which saddle points are adjacent is straightforward \cite{Berry:1991}.  When rotating $k$ around the origin in the complex plane,  the steepest descent manifolds $\mathcal{J}_j$ through simple saddle points execute a half rotation. Two saddle points $\bm{x}_j$ and $\bm{x}_l$ are adjacent if and only if there exists a parameter $k$ for which the steepest descent manifold $\mathcal{J}_j$ of the saddle point $\bm{x}_j$ includes the other saddle point $\bm{x}_l$, \textit{i.e.}, $\bm{x}_l \in \mathcal{J}_j$.  When no such parameter exists for a connection between the saddle points $\bm{x}_j$ and $\bm{x}_l$, no Stokes phenomenon may occur, and so these points are not adjacent to each other.
   
    This visual procedure is clearly not practical for multidimensional integrals. The standard methods for inferring adjacency are hyperasymptotics \cite{Howls:1997, Daalhuis:1999} and Borel--Pad\'e methods \cite{Aniceto:2018bis}, which extract the Stokes constants from the asymptotic series, and, more recently, the monodromy of the Gauss--Manin system satisfied by the integral \cite{Crew:2026}. The first two require the evaluation of high orders of coefficients in the expansions around each saddle point, while the last requires the derivation of a differential system whose rank equals the number of saddle points. All of them become computationally expensive as the dimension and the number of saddle points grow.

    Note that in the Borel plane, the concept of adjacency of $\bm{x}_j$ and $\bm{x}_l$ translates to the images $t_j=-\rmi f(\bm{x}_j)$ and $t_l=-\rmi f(\bm{x}_l)$ of the saddle points there lying on the same Riemann sheet and so not being obscured by the presence of a cut from an intermediate point $t_p=-\rmi f(\bm{x}_p)$.

    In a recent paper \cite{Aniceto:2026}, the authors of this work introduced the \textit{South-East rule}, which provides a simple geometric connection between Picard--Lefschetz theory and resurgence for the case of \cref{eq:target} with integration over the real hyperplane $C = \mathbb{R}^d$, an exponent $f$ that is real on $\mathbb{R}^d$, and $k > 0$. Given the images $t_j = -\rmi f(\bm{x}_j)$ of the saddle points in the complex Borel plane and their adjacency relations, a set of simple geometric rules identifies the relevant saddle points, \textit{i.e.}, those which contribute to the asymptotic representation of the integral.

    The South East rule uses two inputs, the adjacency of the saddle points, \textit{i.e.}, the knowledge of the Stokes constants, and the geometric rules governing the images of the saddle points in the Borel plane. Hence the method still relies on the prior calculation of the Stokes constants, with the associated computational costs of the higher-order coefficients \cite{Howls:1997, Aniceto:2018bis} that must still be expended.
  
    In this paper, we propose a new efficient method to evaluate the Stokes constants for integrals of the form \eqref{eq:target}, and hence the adjacency relations, using homotopy continuation \cite{Huber:1995, Lindberg:2023} and higher-order Stokes phenomena \cite{Howls:2004, Howls:2025}.  Crucially, this approach only requires the leading-order coefficient of each saddle point expansion, and so bypasses both the computation of high-order coefficients and the derivation of the Gauss--Manin system. The Julia package HomotopyResurgence.jl \cite{Feldbrugge:2026HomotopyResurgence} implements the method.
   
    In what follows, we will assume only polynomial and rational exponents, though the technique proposed in this paper extends to more general holomorphic exponents.

    \textit{Outline:} \Cref{sec:Theory} reviews Picard--Lefschetz theory and resurgence. \Cref{sec:Polynomial} presents the algorithm for polynomial exponents. It starts from the Stokes constants of a factorisable reference integral and carries them along a homotopy to the integral of interest, with an update rule at every higher-order Stokes phenomenon. \Cref{sec:Rational} lifts rational exponents to polynomial ones. \Cref{sec:Examples} demonstrates the method for six integrals. \Cref{sec:Conclusion} summarises the method and its limits.

    \section{Picard--Lefschetz theory and resurgence}\label{sec:Theory}
    To set the notation and ensure this paper is self-contained, we briefly review the essential points of Picard--Lefschetz theory and the mathematical field of resurgence. 
    
    \subsection{Picard--Lefschetz theory}
    Picard--Lefschetz theory formalises the saddle point method. We deform the original integration domain $C$ into the multidimensional complex plane onto a set of steepest descent manifolds $C \cong \sum_j n_j \mathcal{J}_j$ without crossing singularities, leading to the Picard--Lefschetz formula
    \begin{align}
        \Psi(k) = \left(\frac{k}{2\pi\rmi}\right)^{d/2}\sum_j n_j \int_{\mathcal{J}_j} e^{\rmi k f(\bm{x})}\mathrm{d}\bm{x}\,,\label{eq:PicardLefschetz}
    \end{align}
    with the steepest descent manifold $\mathcal{J}_j$ associated with the saddle point $\bm{x}_j$ 
    \begin{align}
        \nabla f(\bm{x}_j)=\bm{0}\,.
    \end{align}
   Whereas the traditional saddle point method yields an approximation in the limit of large $k$, the Picard--Lefschetz decomposition is exact.   The steepest descent manifold $\mathcal{J}_j$ of the stationary point $\bm{x}_j$ is defined in terms of the real part of the exponent $h(\bm{x})=\text{Re}\left[\rmi k f(\bm{x})\right]$. 
    To construct the manifold $\mathcal{J}_j$, associate $\bm{x} = \bm{u}^1 + \rmi\bm{u}^2 \in \mathbb{C}^d$ with $(\bm{u}^1, \bm{u}^2)\in \mathbb{R}^{2d}$ and follow the downward flow $\mathrm{d} \bm{u}/\mathrm{d}\tau = -\nabla_{\bm{u}} h(\bm{u})$ with respect to the Euclidean metric on $ \mathbb{R}^{2d}$. The steepest descent manifold $\mathcal{J}_j$ consists of the points whose backward flow reaches $\bm{x}_j$ as $\tau \to -\infty$. The steepest ascent manifold $\mathcal{K}_j$ consists of the points whose flow reaches $\bm{x}_j$ as $\tau \to \infty$.
    In this paper, we assume the function $f$ to be a function consisting of only non-degenerate stationary points, with a nonsingular Hessian $\mathcal{H} f(\bm{x}_j)$.  From the Cauchy--Riemann equations, it follows that every stationary point is a saddle point in $\mathbb{C}^d$ and that the imaginary part of the exponent $\text{Im}[\rmi k f(\bm{x})]$ stays constant along the descent manifold. The weight $n_j \in \mathbb{Z}$ is given by the number of times the integration contour $C$ intersects the steepest ascent manifold $\mathcal{K}_j$, formally expressed as
    \begin{align}
        n_j = \langle C, \mathcal{K}_j\rangle\,.    
    \end{align}
    When the descent manifold $\mathcal{J}_j$ contributes, with a non-zero intersection number $n_j$, the saddle point $\bm{x}_j$ is said to be {\em relevant}. When the descent manifold $\mathcal{J}_j$ has an intersection number $n_j=0$, it does not contribute, and the saddle point $\bm{x}_j$ is said to be {\em irrelevant}.

    \subsection{Resurgence asymptotics}
    Expanding the integral along the descent manifold $\mathcal{J}_j$,
    \begin{align}
        \Psi^{(j)}(k) = \left(\frac{k}{2\pi\rmi}\right)^{d/2} \int_{\mathcal{J}_j} e^{\rmi k f(\bm{x})}\mathrm{d}\bm{x}\,,
    \end{align}
    in inverse powers of the parameter $k$ yields the asymptotic series
    \begin{align}
        \Psi^{(j)}(k)
        \sim e^{\rmi k f(\bm{x}_j)} \sum_{m=0}^\infty \frac{T_m^{(j)}}{k^m}\,,\label{eq:series}
    \end{align}
    with the coefficients $T_m^{(j)}$ associated to the saddle point $\bm{x}_j$. The partial sum $\sum_{m=0}^{M-1} T_m^{(j)}/k^m$ first converges towards the exact value of $\Psi^{(j)}(k)$ before it diverges as we increase $M$. The general formal asymptotic expansion of the integral
    \begin{align}
        \Psi(k) \sim \sum_{j} n_j e^{\rmi k f(\bm{x}_j)} \sum_{m=0}^\infty \frac{T_m^{(j)}}{k^m}
    \end{align}
    is known as the transseries of $\Psi$. 
    
\begin{figure}
        \centering
        \begin{subfigure}[b]{0.32\textwidth}
            \clickanimation{HOS_anim}{12}{114}
        \end{subfigure}
        \begin{subfigure}[b]{0.32\textwidth}
            \includegraphics[width = \linewidth]{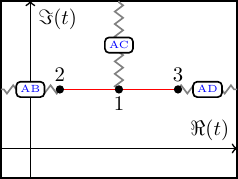}
        \end{subfigure}
        \begin{subfigure}[b]{0.32\textwidth}
            \includegraphics[width = \linewidth]{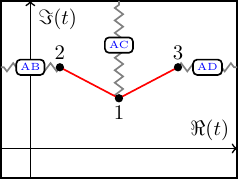}
        \end{subfigure}
        \caption{A sketch of a higher-order Stokes phenomenon in the Borel plane, with the branch point singularities associated with the saddle points (the black points), the branch cuts separating the Riemann sheets (the grey zigzag lines) and their adjacency relations (the red lines). The higher-order Stokes phenomenon marks the change of the Riemann sheet structure of the Borel transform. \textit{Left:} The three saddle points are adjacent and can see each other. \textit{Centre:} The three saddle points are collinear. This is the higher-order Stokes phenomenon. \textit{Right:} Saddle points $2$ and $3$ are no longer adjacent, as the branch cut associated with saddle point $1$ moves in between the branch points associated with saddle points $2$ and $3$. Saddle point $1$ obstructs their view. For an accompanying animation, see the \href{https://jfeldbrugge.github.io/Computing-Stokes-Constants-by-Homotopy/}{webpage}.}\label{fig:HOS}
    \end{figure}

    The mathematical field of resurgence allows us, in principle, to approximate these integrals with any desired precision by leveraging the resurgence identity
    \begin{align}
        T_M^{(j)} \sim \frac{1}{2 \pi \rmi} \sum_{l} \sum_{m=0}^{\infty} K_{jl}\frac{(M-m-1)!}{F_{jl}^{M-m}}T_m^{(l)}\,,\label{eq:resurgence}
    \end{align}
    relating the coefficients of different saddle points,
    with the Stokes constants $K_{jl} \in \mathbb{Z}$ and the singulants $F_{jl}= \rmi\left(f(\bm{x}_j) - f(\bm{x}_l)\right)$ \cite{Berry:1991, Howls:1997, Howls:2004}. The Stokes constant $K_{jl}$ measures the non-perturbative topological nature of the integral by capturing the connectivity of the pair of saddle points $\bm{x}_j$ and $\bm{x}_l$. Explicitly, the steepest descent manifold $\mathcal{J}_j$ rotates as we vary the phase of the parameter $k$. Up to its sign, the Stokes constant $K_{jl}$ counts the descent paths that reach the saddle point $\bm{x}_l$ starting from $\bm{x}_j$ at some phase of $k$, each path counted with its orientation. Whereas Picard--Lefschetz theory operates in the complexified integration domain $\mathbb{C}^d$, resurgence is most naturally expressed in the Borel plane, associated with the image of the exponent, where the saddle points $\bm{x}_j$ are mapped to branch point singularities of the Borel transform located at $t_j =-\rmi f(\bm{x}_j)$, so that the singulant $F_{jl} = t_l - t_j$ is the vector joining two Borel singularities. In the Borel plane, the Stokes constants are related to the Riemann sheet structure of the Borel transform in the Borel plane \cite{Berry:1991, Howls:1997}. The saddle points map to branch point singularities, and the Stokes constants are conveniently visualised as the adjacency graph in the Borel plane (see \cref{fig:HOS}). 
    
    The Stokes constants $K_{jl}$ determine the relevance of the saddle points as we vary the parameter $k$ in the complex plane. When two points $\bm{x}_j$ and $\bm{x}_l$ are adjacent ($K_{jl} \neq 0$), they can undergo a Stokes phenomenon at which the intersection numbers change, \textit{i.e.}, 
    \begin{align}
        n_l \mapsto n_l + \epsilon \, n_j K_{jl}\,,
    \end{align}
    where $\epsilon=1$ when $\mathrm{Im}(kF_{jl})$ rises through zero as $k$ varies along its path and $\epsilon = -1$ otherwise.
    While the intersection numbers $n_j$ may change, the Stokes constants themselves do not depend on the amplitude or phase of the parameter $k$. However, the Stokes constants can change under a continuous deformation of the integral in a so-called higher-order Stokes phenomenon \cite{Howls:2004}. As we smoothly deform the exponent $f(\bm{x})$, the branch points associated with the saddle points move in the Borel plane. The Stokes constants change when one branch point moves between two other branch points, ``obscuring'' their vision (see \cref{fig:HOS}). An animation of this higher-order Stokes phenomenon accompanies the paper at the accompanying  \href{https://jfeldbrugge.github.io/Computing-Stokes-Constants-by-Homotopy/}{webpage}. 
    
    When the branch points $t_j, t_p, t_l$ associated with three saddle points $\bm{x}_j, \bm{x}_p, \bm{x}_l$ are collinear, where the branch point associated with $\bm{x}_p$ crosses the segment between the branch points associated with $\bm{x}_j$ and $\bm{x}_l$, the Stokes constant of the outer pair transforms as
    \begin{align}
        K_{jl} \mapsto K_{jl} + \sigma K_{jp} K_{pl}\,,\label{eq:HOS}
    \end{align}
    with $\sigma = +1$ when the critical value of $\bm{x}_p$ crosses the directed segment from the critical value of $\bm{x}_j$ to that of $\bm{x}_l$ from its left to its right, and $\sigma = -1$ when it crosses from right to left. The same event changes $K_{lj}$ by the same rule with $j$ and $l$ exchanged.
    
   The rule \eqref{eq:HOS} follows from the exact remainder of the truncated asymptotic series \eqref{eq:series} of $\bm{x}_j$, which contains the complete contributions of the saddle points adjacent to $\bm{x}_j$, weighted by their Stokes constants \cite{Berry:1991, Howls:2004}. Expanding the contribution of an intermediate saddle point $\bm{x}_p$ in the same way yields a double integral whose inner integrand has a simple pole. This pole crosses the path of integration exactly when the Borel singularity $t_p$ crosses the segment from $t_j$ to $t_l$, and its residue reproduces the remainder term of the pair $(\bm{x}_j, \bm{x}_l)$ with the coefficient $\sigma K_{jp}K_{pl}$, which adds to $K_{jl}$. We give the derivation in appendix \ref{app:HOSorigin}.
    Seen from the saddle point $\bm{x}_l$, the crossing runs in the opposite direction, so the same event changes $K_{lj}$ by $-\sigma K_{lp}K_{pj}$. With the normalisation $T_0^{(j)} = 1/\sqrt{\det \mathcal{H}f(\bm{x}_j)}$ of the series, the Stokes constants are antisymmetric, $K_{jl} = -K_{lj}$, and the rule \eqref{eq:HOS} preserves this antisymmetry. This updating rule is the jump that Cecotti and Vafa found for solitons \cite{Cecotti:1993}, and it also appears in parametric resurgence \cite{Aniceto:2024}.
    
    When three branch points are collinear, but the outer branch points are not adjacent to the inner branch point, \textit{i.e.}, $K_{jp} = 0$ or $K_{pl}=0$, the branch points live on different Riemann sheets of the Borel transform and the higher-order Stokes transition does not take place.
    
    \section{Polynomial exponent functions}\label{sec:Polynomial}
    Historically, the Stokes constants were extracted from the coefficients $T_m^{(j)}$ of the transseries, associated with the saddle point $\bm{x}_j$, using either hyperasymptotics \cite{Daalhuis:1999} or Borel-Pad\'e methods \cite{Aniceto:2018bis}. The computation of the exact $T_m^{(j)}$ generally increases in cost and complexity as $d$ increases and we encounter more saddle points. In this paper, we propose a new method based on higher-order Stokes transitions and homotopy which does not require any knowledge of the asymptotic series beyond the first term $T_0^{(j)}$. 

    We first focus on the exponential integral with the polynomial exponent $f(\bm{x}) \in \mathbb{C}[x_1,\dots,x_d]$, denoted as $P(\bm{x})$. We start with one-dimensional integrals, move to factorisable integrals, after which we combine these analyses to build our method for the evaluation of the Stokes constants of a general $d$-dimensional integral with polynomial exponents.
    
    \subsection{Rotating around the origin}
    For one-dimensional integrals, we identify the adjacency relations by deforming the parameter $k$ in the complex plane. Varying $k$ along the $|k|$ circle, \textit{i.e.}, $k=|k|e^{\rmi \theta}$, we check whether there exists an angle $\theta \in [0,2\pi)$ for which $x_l \in \mathcal{J}_j$. As the phase of the integrand is constant along the descent manifold $\mathcal{J}_j$, it suffices to check the intersections for the phase $\theta = \pi/2 - \arg(f(x_l) - f(x_j))$, for which $kF_{jl} > 0$. We illustrate this procedure for the canonical one-dimensional integral with $f(x)=x^n/n-x$, namely
    \begin{align}\label{eq:refsyst}
        \Psi(k) = \sqrt{\frac{k}{2\pi\rmi}} \int e^{\rmi k\left(x^n/n -x\right)}\mathrm{d}x\,.
    \end{align}
    The integral has $n-1$ simple saddle points $x_j$ located at the roots of unity 
    \begin{align}\label{eq:roots}
        e_j = e^{2\pi j \rmi /(n-1)}\,,
    \end{align}
    with $j=1,2,\dots, n-1$.
    The contours of integration are chosen to be the descent manifolds passing over the saddle points, running between asymptotic valleys as $|x|\rightarrow+\infty$ as a function of $k$.  These integrals will form the fundamental basis set for our homotopy method.

\begin{figure}
        \centering
        \begin{subfigure}[b]{0.19\textwidth}
            \includegraphics[width = \linewidth]{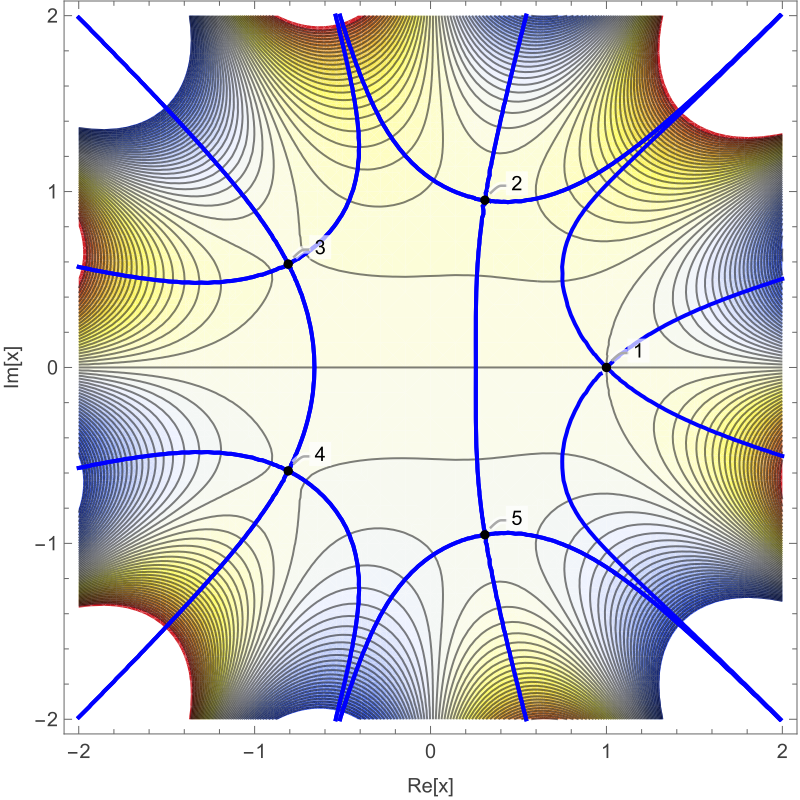}
            \caption{$\alpha = 0$}
        \end{subfigure}
        \begin{subfigure}[b]{0.19\textwidth}
            \includegraphics[width = \linewidth]{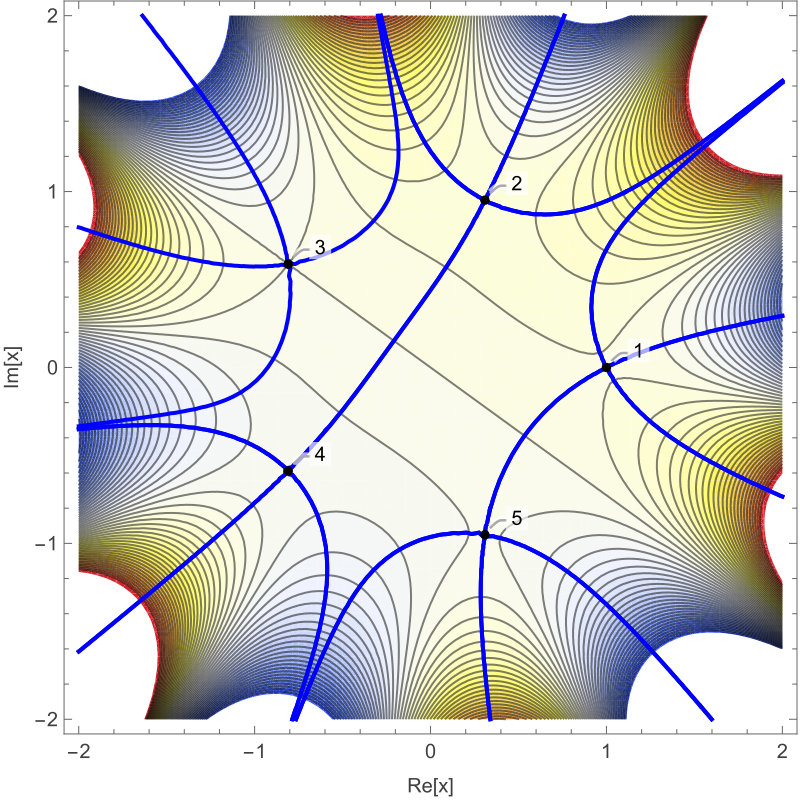}
            \caption{$\alpha = 1/5$}
        \end{subfigure}
        \begin{subfigure}[b]{0.19\textwidth}
            \includegraphics[width = \linewidth]{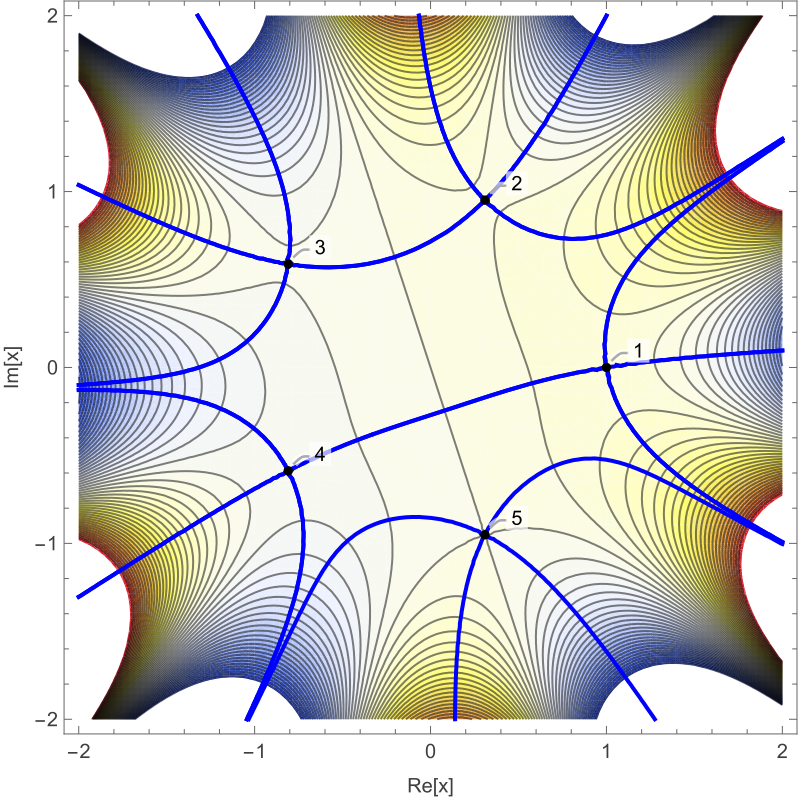}
            \caption{$\alpha = 2/5$}
        \end{subfigure}
        \begin{subfigure}[b]{0.19\textwidth}
            \includegraphics[width = \linewidth]{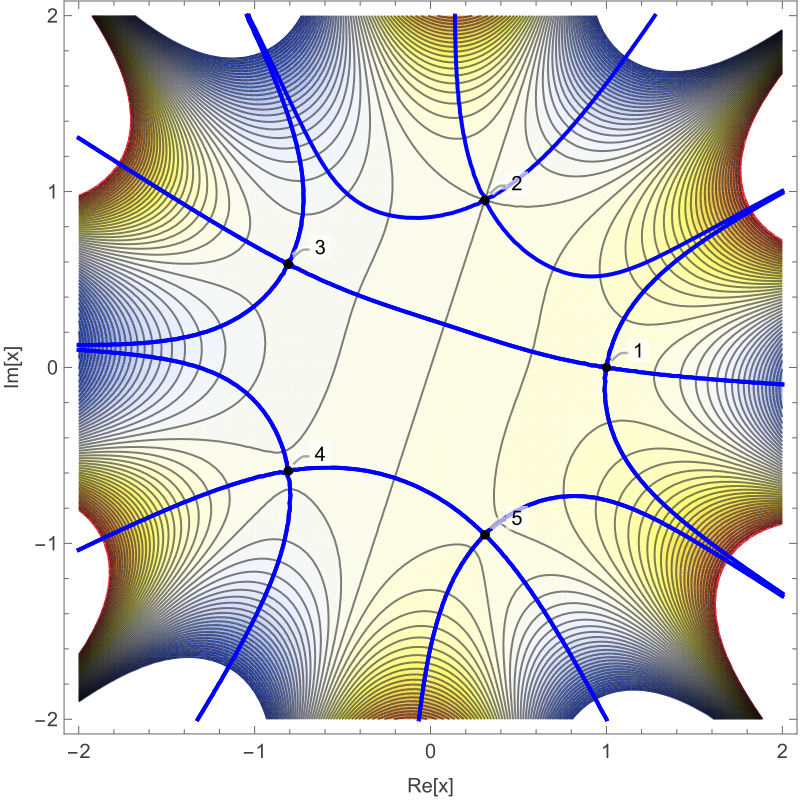}
            \caption{$\alpha = 3/5$}
        \end{subfigure}
        \begin{subfigure}[b]{0.19\textwidth}
            \includegraphics[width = \linewidth]{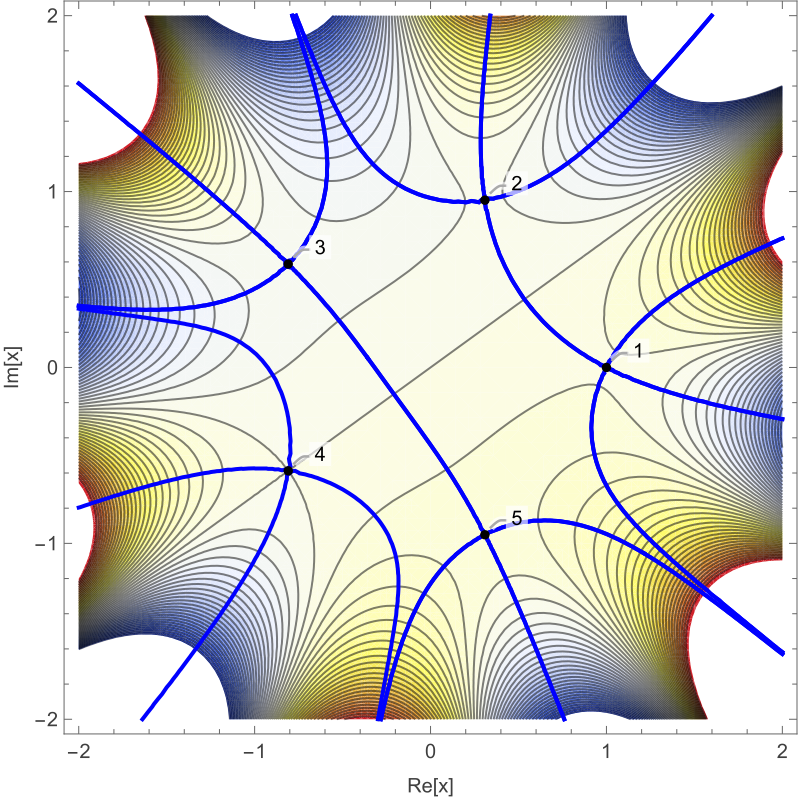}
            \caption{$\alpha = 4/5$}
        \end{subfigure}
        \caption{We evaluate the steepest descent and ascent manifolds (blue) of the saddle points (black) of the integral with the exponent $\rmi k (x^n/n-x)$ for $n=6$ while rotating $k=e^{\rmi \pi \alpha}$ around the origin for $\alpha = 0, 1/5, \dots, 4/5$. The background contours plot the real part of the exponent $\text{Re}[\rmi k (x^n/n-x)]$. The steepest descent manifolds run between the red regions, and the steepest ascent manifolds run between the blue regions.}\label{fig:rotate}
    \end{figure}

    As $k$ makes one complete simple loop around the origin, by contrast the descent manifolds $\mathcal{J}_j$ execute a half rotation. For each pair $x_j$ and $x_l$ there indeed exists an angle $\theta$ for which $x_l \in \mathcal{J}_j$. Moreover, at these special values of $\theta$, for each pair of saddle points, they are connected by precisely one steepest descent path. See \cref{fig:rotate} for an illustration of the case $n=6$. An animation of the complete rotation of $k$, in which every pair of saddle points sees each other, accompanies the paper at the \href{https://jfeldbrugge.github.io/Computing-Stokes-Constants-by-Homotopy/}{webpage}. The adjacency graph is fully connected.

    The saddle points have the critical values
    \begin{align}
        f(e_j) = \frac{n-1}{n} e^{\rmi \pi\left(1 + \frac{2j}{n-1}\right)}\,,
    \end{align}
    and map to the Borel singularities $t_j = -\rmi f(e_j) = \frac{n-1}{n} e^{\rmi \pi\left(\frac{1}{2} + \frac{2j}{n-1}\right)}$.
    The first term in the asymptotic series of the saddle point $e_j$ is given by
    \begin{align}\label{eq:T0_1}
        T_0^{(j)} = \pm \frac{1}{\sqrt{f''(e_j)}}\,,
    \end{align}
    with the second-order derivative 
    \begin{align}
        f''(e_j) = (n-1) e^{\rmi\frac{2\pi  j (n-2)}{n-1}}\,.
    \end{align}
    Without loss of generality, we select the orientation of the descent manifolds, or equivalently the Riemann sheet on which we evaluate the square root in \cref{eq:T0_1}, such that the first coefficient of the asymptotic series assumes a phase,
    \begin{align}\label{eq:T0_ref}
        T_0^{(j)} = \frac{e^{\frac{ \rmi j \pi}{n-1}}}{\sqrt{n-1}}\,.
    \end{align}
   Then, by inspection of the relative orientations of the descent manifolds as they connect at Stokes phenomena (e.g., see figure \ref{fig:rotate}) the adjacency matrix $K_{jl}$ of Stokes constants between $e_j$ and $e_l$ may be read off as
    \begin{align}\label{eq:original-stokes}
        K = \begin{pmatrix}
            0 & 1 & 1 & \cdots & 1\\
            -1 &  0 & 1 & \cdots & 1\\
            -1 &  -1 & 0 & \cdots & 1\\
            \vdots & \vdots & \vdots & \ddots & \vdots \\ 
            -1 & -1 & -1 & \cdots & 0
        \end{pmatrix}\,,
    \end{align}
    \textit{i.e.}, $K_{jl} = \mathrm{sgn}(l-j)$, with the sign convention of the resurgence identity \eqref{eq:resurgence}. 

    The reference integral thus comes with its Stokes constants at no computational cost: they follow for every $n$ from the geometry of the descent manifolds alone, without computing any coefficient of the asymptotic series. As independent checks, Borel--Pad\'e methods \cite{Aniceto:2018bis, Aniceto:2026} confirm these Stokes constants from the asymptotic series, and the monodromy of the Gauss--Manin system of the exponent \cite{Crew:2026}, computed with IntegralResurgence.jl \cite{Feldbrugge:2026IntegralResurgence}.  

    The Stokes constants have a specific sign, which depends on how the asymptotic series are normalised. The leading coefficient \eqref{eq:T0_1} is defined only up to a sign, which fixes the direction in which the descent manifold $\mathcal{J}_j$ is traversed. Reversing the sign of $T_0^{(j)}$ reverses the sign of all the coefficients $T_m^{(j)}$, and consequently, by the resurgence relation \eqref{eq:resurgence}, the signs of the $j$-th row and column of $K$, while the magnitudes $|K_{jl}|$ are unchanged. 
    
   For the reference integral, $e_j^{n-1} = 1$ gives $f''(e_j) = (n-1)/e_j$, so that \eqref{eq:T0_1} becomes $T_0^{(j)} = \pm\sqrt{e_j}/\sqrt{n-1}$. In \eqref{eq:T0_ref} we choose to take  $\sqrt{e_j} = e^{\rmi\pi j/(n-1)}$. %
    With this choice of phase for $e_j$, $T_0^{(j)}$ rotates smoothly as $e_j$ moves around the unit circle, and the Stokes constants take the simple form $K_{jl} = \mathrm{sgn}(l-j)$. The principal branch of the square root in \eqref{eq:T0_1} would instead measure the phase of $e_j$ between $-\pi$ and $\pi$. It agrees with \eqref{eq:T0_ref} for the saddle points in the upper half of the unit circle, but gives the opposite sign for those with $j/(n-1) > 1/2$, and so reverses the signs of their rows and columns of $K$. Both choices are valid, provided $K$ is computed with the same normalisation, and in this work we use \eqref{eq:T0_ref} and its respective Stokes matrix \eqref{eq:original-stokes}. %
\    Note that reversing the ordering of the saddle points transposes $K$.

    \subsection{Factorisable integrals}
    Next, we consider the factorisable integral 
    \begin{align}
        \Psi(k) = \left(\frac{k}{2\pi\rmi}\right)^{d/2} \int e^{\rmi k \sum_{j=1}^d R_j(x_j)}\mathrm{d}\bm{x}\,,
    \end{align}
    where the multivariate polynomial $R(\bm{x})$ is the sum of the univariate polynomials $R_1,\dots, R_d \in \mathbb{C}[x]$,
    \begin{align}
        R(\bm{x}) = R_1(x_1) + \dots + R_d(x_d)\,.
    \end{align}
    The saddle points of the exponent $R$ form a finite lattice, \textit{i.e.}, the point $\bm{x}_j = (r_{j_1},\cdots, r_{j_d})$ is a saddle point of $R$ if and only if each coordinate $r_{j_n}$ is a saddle point of the univariate polynomial $R_n$. The steepest descent manifold $\mathcal{J}_j$ of saddle point $\bm{x}_j$ consists of the Cartesian product of the one-dimensional steepest descent manifolds $\mathcal{J}_{j_n}^{(n)}$ of $r_{j_n}$ associated with the polynomial $R_n$, 
    \begin{align}
        \mathcal{J}_j = \mathcal{J}_{j_1}^{(1)} \times \dots \times \mathcal{J}_{j_d}^{(d)}\,.
    \end{align}
    
   We now need to determine how the Stokes constants of the one-dimensional integrals extend to their product. To start, we note that critically, two saddle points $\bm{x}_j$ and $\bm{x}_l$ differing only in the $n$-th coordinate are adjacent if and only if the saddle points $r_{j_n}$ and $r_{l_n}$ are adjacent in the context of the univariate polynomial $R_n$. To see this, observe that when $r_{j_n}$ and $r_{l_n}$ are adjacent, there exists a phase $\theta_n$ of the parameter, $k = |k| e^{\rmi\theta_n}$, for which $r_{l_n} \in \mathcal{J}_{j_n}^{(n)}$ and consequently $\bm{x}_l \in \mathcal{J}_j$. If any of the univariate saddle points $r_{j_n}$ and $r_{l_n}$ are not adjacent, then neither are the corresponding saddle points $\bm{x}_j$ and $\bm{x}_l$.

    When the saddle points $\bm{x}_j$ and $\bm{x}_l$ differ in two or more coordinates, they are not adjacent. To see this, let us assume that they only differ in the $n$-th and $m$-th coordinates. Furthermore, let us assume that saddle point $r_{j_n}$ is adjacent to saddle point $r_{l_n}$ with respect to $R_n$ and saddle point $r_{j_m}$ is adjacent to saddle point $r_{l_m}$ with respect to $R_m$. It follows that there exist two angles $\theta_n$ and $\theta_m$ for which respectively  $r_{l_n} \in \mathcal{J}_{j_n}^{(n)}$ and  $r_{l_m} \in \mathcal{J}_{j_m}^{(m)}$. However, as generically $\theta_n \neq \theta_m$, there does not exist an angle $\theta$ such that $\bm{x}_l \in \mathcal{J}_j$. When we come across a situation with $\theta_n = \theta_m$, this coincidence does not survive a general perturbation of $R$. 

    Given the two-dimensional example, $R(x_1,x_2) = R_1(x_1) + R_2(x_2)$ with $R_1(x)=x^4/4-x$ and $R_2(x)=x^5/5-x$, we find $3 \times 4 = 12$ saddle points. Consequently, we aim at mapping the $3\times 3$ adjacency matrix $K^{(1)}$ of $R_1$ and the $4\times 4$ adjacency matrix $K^{(2)}$ into a $12 \times 12$ adjacency matrix of $R$. This is algebraically captured by the Kronecker sum of the one-dimensional adjacency matrices
    \begin{align}
        K = K^{(1)} \oplus K^{(2)}
    \end{align}
    following from the Thom–Sebastiani theorem \cite{SebastianiThom1971}. When applied to the sum of $d$ univariate polynomials, we obtain the identity 
    \begin{align}
        K &= K^{(1)} \oplus K^{(2)} \oplus \cdots \oplus K^{(d)} \nonumber\\
        &= \sum_{n=1}^d I \otimes \cdots \otimes I \otimes K^{(n)} \otimes I \otimes \cdots \otimes I\,,\label{eq:KroneckerSum}
    \end{align}
    with the saddle points $\bm{x}_j$ ordered lexicographically in $(j_1,\dots,j_d)$. The identity holds for the signed Stokes constants, when we normalise the series of $\bm{x}_j$ by the product $T_0^{(j)} = \prod_{n=1}^d T_0^{(j_n)}$ of the one-dimensional normalisations. 

    \subsection{Homotopy continuation}\label{sec:Homotopy}

    This leads us to the key insight of this paper. Using homotopy continuation and higher-order Stokes phenomena, we evaluate the Stokes constants of the integral \eqref{eq:target} with a general multinomial exponent $f(\bm{x})=P(\bm{x})$. 
    
    Given a general multinomial $P(\bm{x})$, B\'ezout's theorem states that the number of saddle points is bounded by the product of the degrees of the first-order derivatives $\partial P(\bm{x}) / \partial x_j$, \textit{i.e.}, the number of saddle points of $P$ $\leq \prod_{j=1}^d \text{deg }\frac{\partial P(\bm{x}) }{\partial x_j}$. Take the reference polynomial
    \begin{align}
        R(\bm{x}) = \sum_{j=1}^d c_j \left(\frac{x_j^{m_j}}{m_j} -x_j\right)\label{eq:reference}
    \end{align}
    with a set of non-zero constants $c_j \in \mathbb{C}$ and let  
    \begin{align}
        m_j \geq \text{deg } \frac{\partial P}{\partial x_j} + 1\,.
    \end{align}
    The reference polynomial has $\prod_{j=1}^d (m_j-1)$ saddle points, at least as many as $P$. The constants $c_j$ ensure that the critical values of $R(\bm{x})$ are distinct, but do not influence the saddle points.
    
    Consider the homotopy
    \begin{align}\label{eq:homotopy}
        H(\bm{x}, \lambda) = \lambda P(\bm{x}) + \gamma (1-\lambda) R(\bm{x})\,,
    \end{align}
    interpolating between $\gamma R$ and $P$ for $\lambda \in [0,1]$. In this homotopy, we will consider a general non-zero constant $\gamma \in \mathbb{C}$ to ensure that the homotopy $H$ has only simple saddle points (or does not involve a higher order Stokes phenomenon involving 4 or more saddle points). If saddle points coalesce, for some $\lambda$, a variation of the constant $\gamma$, followed by restarting the homotopy in $\lambda$ will unfold the catastrophe and render the Hessian nondegenerate at the saddle points. This is the gamma trick of total-degree homotopies \cite{Sommese:2005}. For all but finitely many $\gamma$, the saddle points of $H$ stay non-degenerate and finite for $0 \leq \lambda < 1$, so the tracks neither collide nor escape to infinity before $\lambda = 1$.

    As the degree of the partial derivative of the homotopy for $0<\lambda <1$,  
    \begin{align}
        \text{deg } \frac{\partial H}{\partial x_j} 
        &= \max \left[\text{deg }\left[\frac{\partial P}{\partial x_j}\right], \text{deg }\left[x_j^{m_j-1}\right]\right]\nonumber\\
        &= m_j -1\,,
    \end{align}
    B\'ezout's theorem bounds the number of saddle points of $H$ by $\prod_{j}(m_j-1)$ for every $\lambda$. Hence, for the multinomial exponents, the homotopy \cref{eq:homotopy} introduces no new saddle points as $\lambda$ moves between 0 and 1.  In what follows, we use the optimal choice $m_j = \text{deg } \frac{\partial P}{\partial x_j} + 1$. 
    
    As $H(\bm{x},0)=\gamma R(\bm{x})$, at $\lambda = 0$, the saddle points form a Cartesian product of roots of unity
    \begin{align} 
        \bm{x}_j =  (e_{j_1},e_{j_2},\cdots , e_{j_d})\,,\label{eq:lattice}
    \end{align}
    with $j_n \in \{1,2,\dots, m_{n}-1\}$.
    As we continuously increase $\lambda$ to $1$, the saddle points move along tracks $\bm{x}(\lambda)$ either terminating at the saddle points of $P$ or flying off to infinity. Differentiating the defining saddle point equation $\nabla_{\bm{x}} H(\bm{x}(\lambda), \lambda) = \bm{0}$  with respect to $\lambda$, we obtain the first-order ordinary differential equation 
    \begin{align}
        \frac{\mathrm{d} \bm{x}(\lambda)}{\mathrm{d} \lambda} = - [\mathcal{H}_{\bm{x}} H(\bm{x}(\lambda), \lambda)]^{-1}\partial_\lambda \nabla_{\bm{x}} H(\bm{x}(\lambda), \lambda)\,,\label{eq:track}
    \end{align}
    with the saddle points of $R$ as the starting points $\bm{x}(0)$. By solving this equation, starting from the saddle points of $R(\bm{x})$, we efficiently track their evolution as a function of $\lambda$. In practice, we integrate \cref{eq:track} with a predictor-corrector scheme, an Euler step followed by Newton's method on $\nabla_{\bm{x}} H = \bm{0}$, with the step halved until Newton's method converges quickly, so that no track jumps to a neighbouring saddle point.

    During this deformation, the Stokes constants may change at higher-order Stokes phenomena. At each such transition, the critical value of a saddle point $\bm{x}_p$ crosses the straight line segment between the critical values of $\bm{x}_j$ and $\bm{x}_l$ in the Borel plane {\it cf.} figure \ref{fig:HOS}, and the Stokes constant of the outer pair transforms as \cref{eq:HOS}.
    
    The rule \eqref{eq:HOS} holds for normalisations of the series that vary continuously with $\lambda$. Along every track we therefore follow a continuous branch of $T_0^{(j)} = 1/\sqrt{\det \mathcal{H}_{\bm{x}} H(\bm{x}(\lambda),\lambda)}$, starting from the normalisation of the reference integral with the continuous phases $e^{\rmi\pi j_n/(m_n-1)}$ of \cref{sec:Polynomial}, multiplied by $(\gamma c_n)^{-1/2}$ for each coordinate. The factor $\gamma^{-d/2}$ multiplies every series alike and drops out of $K$. At $\lambda = 1$ we convert to the normalisation of $P$. When the continued branch of saddle point $\bm{x}_j$ differs from the chosen one by $s_j = \pm 1$, we replace $K_{jl}$ by $s_j s_l K_{jl}$. For a complex saddle point, we choose the principal branch. For a real saddle point we choose the normalisation of stationary phase, which the Morse index of the saddle point fixes. This choice also settles the real saddle points with $\det \mathcal{H} P < 0$, for which the principal branch is ill-defined, since the rounding error in the imaginary part of the determinant decides on which side of the branch cut it lies.

    Saddle points of multinomial exponents that fly off to infinity leave the analysis and will play no further role in the adjacency for the ultimate target function $f$. We follow them until they leave a large ball and discard them at $\lambda = 1$. A critical value far out in the Borel plane cannot lie between two finite critical values, so by \cref{eq:HOS} a saddle point at infinity no longer changes the Stokes constants between the saddle points of $P$.  \Cref{alg:homotopy} summarises the method.

    \begin{algorithm}[H]
        \caption{Stokes constants of a polynomial exponent by homotopy continuation.}\label{alg:homotopy}
        \begin{algorithmic}[1]
            \Require polynomial exponent $P$, degrees $m_n = \text{deg}\, \partial P/\partial x_n + 1$, generic phases $c_n$ and $\gamma$
            \State Saddle points $\bm{x}_j(0)$ of $R$ (\cref{eq:lattice}), Stokes constants $K$ (\cref{eq:KroneckerSum}), continuous normalisations $T_0^{(j)}$
            \For{$\lambda$ from $0$ to $1$}
                \State Advance every track $\bm{x}_j(\lambda)$ by \cref{eq:track} and discard the tracks that leave a large ball
                \State Continue $T_0^{(j)} = 1/\sqrt{\det \mathcal{H}_{\bm{x}} H}$ along every track, keeping track of the Riemann sheets of the square root.
                \For{every crossing of the critical value of $\bm{x}_p$ over the segment between those of $\bm{x}_j$ and $\bm{x}_l$, in order of $\lambda$}
                    \State $K_{jl} \mapsto K_{jl} + \sigma K_{jp} K_{pl}$ and $K_{lj} \mapsto K_{lj} - \sigma K_{lp} K_{pj}$
                \EndFor
            \EndFor
            \State Compare the analytically continued coefficients $T_0^{(j)}$ with the desired orientations of the steepest descent manifolds and update the signs of the Stokes constants accordingly: $K_{jl} \mapsto s_j s_l K_{jl}$
        \end{algorithmic}
    \end{algorithm}

    When the polynomial $P$ is sparse, generally having fewer saddle points than B\'ezout's upper bound, it is possible to optimise the reference polynomial using polyhedral homotopy \cite{Huber:1995, Lindberg:2023}. However, in order to use polyhedral homotopy for the evaluation of adjacency relations, an evaluation of the adjacency relations of these more complicated reference polynomials is essential.

    \section{Rational exponent functions}\label{sec:Rational}
    We now extend our method to exponential integrals with rational exponents
    \begin{align}
        \Psi(k) = \left(\frac{k}{2\pi\rmi}\right)^{d/2} \int e^{\rmi k \frac{P(\bm{x})}{Q(\bm{x})}}\mathrm{d}\bm{x}\,,\label{eq:Rational}
    \end{align}
    with the polynomials $P(\bm{x}), Q(\bm{x}) \in \mathbb{C}[x_1,\dots,x_d]$, where $Q$ has no zeros on the integration domain. The contours of integration, which determine the asymptotics, are descent manifolds passing over the saddle points in $\mathbb{C}^d$. These saddle points satisfy
    \begin{align}
        \nabla \left(\frac{P(\bm{x}_j)}{Q(\bm{x}_j)}\right) =  \frac{Q(\bm{x}_j) \nabla P(\bm{x}_j)-P(\bm{x}_j)\nabla Q(\bm{x}_j)}{Q(\bm{x}_j)^2} = \bm{0}\,.
    \end{align}
    
    We cannot directly apply the homotopy idea of \cref{sec:Polynomial} to the rational exponent, as the homotopy will generally include saddle points that move in from infinity to those of $P(\bm{x})/Q(\bm{x})$. We have no way to evaluate the Stokes constants of these saddle points as they are absent from polynomials of the form \eqref{eq:reference}.
    
    To resolve this problem, we transform \cref{eq:Rational} into an exponential integral with a polynomial exponent. 
    The first step is to introduce a Dirac delta function, as implemented as a residue, to remove the division by $Q$,
    \begin{align}
        \Psi(k) &= \left(\frac{k}{2\pi\rmi}\right)^{d/2}\int e^{\rmi k P(\bm{x})\mu} \delta\left(\mu - 1/Q(\bm{x})\right)\mathrm{d}\bm{x}\mathrm{d}\mu\nonumber\\
        &= \left(\frac{k}{2\pi\rmi}\right)^{d/2}\int Q(\bm{x})\, e^{\rmi k P(\bm{x})\mu}\, \,\delta \left(\mu Q(\bm{x}) - 1\right)\mathrm{d}\bm{x}\mathrm{d}\mu\,,
    \end{align}
    using the identity $\delta(\mu - 1/ Q(\bm{x})) = Q(\bm{x})\,\delta(\mu Q(\bm{x}) - 1)$. 
    Next, we use the Fourier representation of the Dirac delta function, with the integration variable $\nu$ rescaled by $k$, which yields
    \begin{align}
        \Psi(k)
        &= \left(\frac{k}{2\pi\rmi}\right)^{d/2}\frac{k}{2\pi}\int  Q(\bm{x})\, e^{\rmi k \left(P(\bm{x})\mu + \nu\left(\mu Q(\bm{x}) - 1\right)\right)}\mathrm{d}\bm{x}\mathrm{d}\mu\mathrm{d}\nu\,.
    \end{align}
    The adjacency structure is accurately captured  with auxiliary variables (Lagrange multipliers) $x_{d+1}$ and $x_{d+2}$ in the extended exponent
    \begin{align}
        P_{\mathrm{ext}}(\bm{x},x_{d+1},x_{d+2}) = P(\bm{x})x_{d+1} + x_{d+2}\left(x_{d+1} Q(\bm{x}) - 1\right)\,,
    \end{align}
    governing the large $k$ expansion. 
    Note that the extended polynomial exponent preserves the saddle points and critical values of the original integral. The variation with respect to $x_{d+2}$ fixes $x_{d+1} = 1/Q(\bm{x})$, the variation with respect to $x_{d+1}$ fixes $x_{d+2} = -P(\bm{x})/Q(\bm{x})$, and the variation with respect to $\bm{x}$ then reduces to $\nabla (P/Q) = \bm{0}$, with the critical value $P/Q$. 
    
    With the two auxiliary variables $x_{d+1}$ and $x_{d+2}$, we apply the homotopy continuation of \cref{sec:Polynomial} to $P_{\mathrm{ext}}$ and identify the Stokes constants. The lift of the rational exponent to the polynomial exponent raises the degrees of the partial derivatives. Consequently,  many saddle points of the reference integral fly off to infinity.
    When only part of the exponent is rational, it suffices to lift that part. For example, we analyse the mirror of $\mathbb{CP}^2$ with the exponent $f = u + v + 1/(uv)$ (\cref{sec:CP2}) by replacing the rational factor $1/(uv)$ by an auxiliary variable $w$ and adding the constraint $z(wuv - 1)$ with a multiplier $z$.

    \section{Examples}\label{sec:Examples}
    We illustrate the homotopy method with a set of examples. For each example, we have independently validated the Stokes constants derived below with Borel--Pad\'e and Gauss--Manin methods \cite{Aniceto:2018bis, Crew:2026}.  Both are implemented in the accompanying Julia package IntegralResurgence.jl \cite{Feldbrugge:2026IntegralResurgence}. Such a verification is achievable for low-dimensional integrals and becomes increasingly expensive as the dimension and the number of critical points increase. 
    
\begin{figure}
        \centering
        \begin{subfigure}[b]{0.47\textwidth}
            \clickanimation{Hankel_anim}{10}{61}
            \caption{$\lambda = 0$ (animated)}
        \end{subfigure}
        \begin{subfigure}[b]{0.47\textwidth}
            \includegraphics[width = \linewidth]{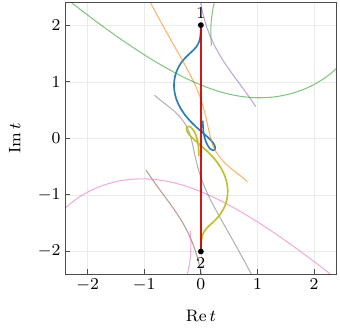}
            \caption{$\lambda = 1$}
        \end{subfigure}
        \caption{Homotopy continuation of the adjacency graph (the red edges, with widths proportional to $|K_{jl}|$) in the Borel plane of the lifted Hankel integral $\int e^{\rmi kP_{\mathrm{ext}}}$ with exponent \eqref{eq:Hankel-lifted}, from the reference integral with $8$ saddle points. The saddle points $1$ and $8$ reach the Borel singularities $t_1 = 2\rmi$ and $t_2 = -2\rmi$ of the Hankel function, and the other six fly off to infinity. Just after $\lambda = 0.82$, the escaping saddle points $3$ and $6$ cross the segment between $1$ and $8$ simultaneously, at opposite points, and the Stokes constant of the surviving pair jumps from $0$ to $2$, the double-width edge at $\lambda = 1$. We use the parameter $\gamma = e^{\rmi\pi/5}$. The coloured curves trace the Borel singularities, one colour per saddle point, from $\lambda = 0$ up to the $\lambda$ of the panel, bold for the saddle points that reach the integral of interest (black dots, labelled as in the text) and thin for those that fly off to infinity (grey dots, with their edges in pale red). For an accompanying animation, see the \href{https://jfeldbrugge.github.io/Computing-Stokes-Constants-by-Homotopy/}{webpage}.}\label{fig:Hankel}
    \end{figure}

    For these examples, we use, without loss of generality the parameter $\gamma = e^{\rmi\pi/5}$.  A different choice changes the intermediate steps but does not influence the results. Animations of the homotopies of \cref{fig:swallowtail,fig:parabolic,fig:Hankel,fig:CP2homotopy,fig:1DLens,fig:2DLens}, which show the Borel singularities move and the Stokes constants change, accompany this paper are published at the \href{https://jfeldbrugge.github.io/Computing-Stokes-Constants-by-Homotopy/}{webpage}.

    \subsection{The swallowtail catastrophe}
\begin{figure}
        \centering
        \begin{subfigure}[b]{0.32\textwidth}
            \clickanimation{Swallowtail_anim}{10}{61}
            \caption{$\lambda = 0$ (animated)}
        \end{subfigure}
        \begin{subfigure}[b]{0.32\textwidth}
            \includegraphics[width = \linewidth]{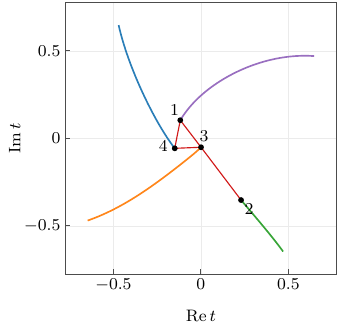}
            \caption{$\lambda = 0.5$}
        \end{subfigure}
        \begin{subfigure}[b]{0.32\textwidth}
            \includegraphics[width = \linewidth]{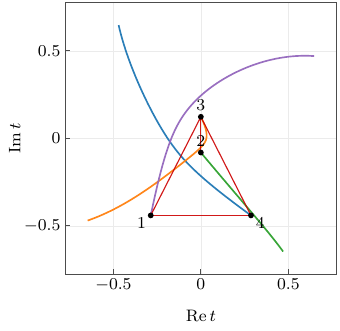}
            \caption{$\lambda = 1$}
        \end{subfigure}
        \caption{Homotopy continuation of the adjacency graph (the red edges, with widths proportional to $|K_{jl}|$, which in this example are all zero or unity) in the Borel plane of the diffraction integral \eqref{eq:swallowtail} associated with the swallowtail catastrophe with $a_1 = a_2 = 0.7$ and $a_3 = -1$. We used the parameter $\gamma = e^{\rmi\pi/ 5 }$. The coloured curves trace the Borel singularities, one colour per saddle point, from $\lambda = 0$ up to the $\lambda$ of the panel, and the black dots, labelled as in the text, mark their current positions. For an accompanying animation, see the \href{https://jfeldbrugge.github.io/Computing-Stokes-Constants-by-Homotopy/}{webpage}.}\label{fig:swallowtail}
    \end{figure}

    The diffraction integral of the unfolding of the swallowtail catastrophe \cite{DLMF36E10} is a classic example of a non-trivial integral with a polynomial exponent. In the notation of the theory, with the integration variable $x$ and the control parameters $\bm{a} = (a_1, a_2, a_3)$ (the variables $t$ and $\bm{x}$ of Ref.~\cite{DLMF36E10}),
    \begin{align}\label{eq:swallowtail}
        \Psi(k) = \sqrt{\frac{k}{2\pi \rmi}} \int_{-\infty}^\infty e^{\rmi k\left(x^5 + a_3 x^3 + a_2 x^2 + a_1 x\right)}\mathrm{d}x\,.
    \end{align}
    In \cref{fig:swallowtail}, we track the evolution of $4$ saddle points from the reference system \eqref{eq:refsyst} with $n=5$, \textit{i.e.}, $f(x)=(x^5/5-x)$, to the target swallowtail integral with the parameters $a_1 = a_2 = 0.7$ and $a_3 = -1$. \footnote{Note that the reference system is itself a special case of a re-scaled swallowtail integral.  The similarity in the form between the reference and the target integrals will generally be the case for simple one-dimensional polynomial exponents. However the point is that knowing the Stokes constants for the reference system the homotopy approach we are able to track and so deduce the Stokes constants associated with the fully unfolded polynomial exponent.}
    
    The saddle points of the fully unfolded swallowtail are at $$x \approx 0.589 - 0.407\,\rmi, -0.858, -0.319, 0.589 + 0.407\,\rmi$$ 
    
   with corresponding singularities in the Borel plane at
    \begin{align}
        (t_1,\dots,t_4) \approx (-0.287 - 0.441\,\rmi,\ -0.081\,\rmi,\ 0.123\,\rmi,\ 0.287 - 0.441\,\rmi)\,,
    \end{align}
    Using the homotopy method \eqref{eq:homotopy} and \eqref{eq:track}, with 
    \begin{align}
        H(\bm{x}, \lambda) = \lambda \left(x^5 + a_3 x^3 + a_2 x^2 + a_1 x\right) + e^{i\pi/5} (1-\lambda) \left(
        \frac{x^{5}}{5} -x
        \right)\,,
    \end{align}
    we find that the Stokes constants of the fully unfolded swallowtail \eqref{eq:swallowtail} for the chosen parameters are
    \begin{align}
        K = \begin{pmatrix}
            0 & 0 & -1 & -1\\
            0 & 0 & 1 & 0\\
            1 & -1 & 0 & -1\\
            1 & 0 & 1 & 0
        \end{pmatrix}\,.\label{eq:KSwallowtail}
    \end{align}

    The paths of the saddle points as a function of $\lambda$ are illustrated in \cref{fig:swallowtail}.  

    \subsection{Parabolic umbilic}
\begin{figure}
        \centering
        \begin{subfigure}[b]{0.47\textwidth}
            \clickanimation{Parabolic_anim}{10}{61}
            \caption{$\lambda = 0$ (animated)}
        \end{subfigure}
        \begin{subfigure}[b]{0.47\textwidth}
            \includegraphics[width = \linewidth]{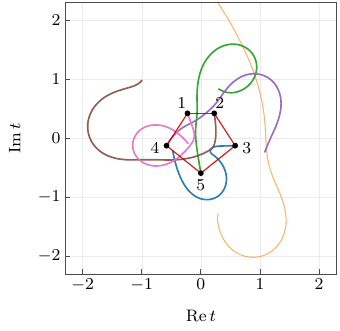}
            \caption{$\lambda = 1$}
        \end{subfigure}
        \caption{Homotopy continuation of the adjacency graph (the red edges, with widths proportional to $|K_{jl}|$) in the Borel plane of the diffraction integral \eqref{eq:parabolic} associated with the parabolic catastrophe with $a_1 = 0.1$, $a_2 = -0.1$, $a_3 = 1$ and $a_4 = 0$. We use parameter $\gamma = e^{\rmi\pi/5}$. The coloured curves trace the Borel singularities, one colour per saddle point, from $\lambda = 0$ up to the $\lambda$ of the panel, and the black dots, labelled as in the text, mark their current positions. The grey dot marks the saddle point that flies off to infinity. For an accompanying animation, see the \href{https://jfeldbrugge.github.io/Computing-Stokes-Constants-by-Homotopy/}{webpage}.}\label{fig:parabolic}
    \end{figure}

    The diffraction integral associated with the parabolic umbilic \cite{Berry:1980} is the codimension 4 canonical two-dimensional catastrophe integral
    \begin{align}\label{eq:parabolic}
        \frac{k}{2\pi \rmi} \int_{\mathbb{R}^2} e^{\rmi k P(x_1,x_2)}\mathrm{d}x_1 \mathrm{d}x_2\,,
    \end{align}
    with the exponent
    \begin{align}
        P(x_1,x_2) = x_1^2 x_2 + x_2^4 + a_1 x_1^2 + a_2 x_2^2 + a_3 x_1 + a_4 x_2\,,
    \end{align} 
    with the control parameters $\bm{a} = (a_1, \dots, a_4)$. The parabolic integral has $5$ saddle points. Working with the reference integral with $m_1=3$ and $m_2=4$, 
    using the homotopy
    \begin{align}
        \begin{split}
        H(\bm{x}, \lambda) ={}& \lambda \left(x_1^2 x_2 + x_2^4 + a_1 x_1^2 + a_2 x_2^2 + a_3 x_1 + a_4 x_2\right)\\
        &+ e^{i\pi/5} (1-\lambda) \left(
        c_1\left(\frac{x_1^{3}}{3} -x_1\right) + 
        c_2\left(\frac{x_2^{4}}{4} -x_2\right)
        \right)\,,
        \end{split}
    \end{align}
    (for arbitrary constants $c_1, c_2$), the adjacency graph of the reference integral consists of six saddle points forming two triangles joined by three edges (see \cref{fig:parabolic}). As $\lambda$ increases, one of the six saddle points moves off to complex infinity. We track the Stokes constants of the six saddle points in the homotopy and, at $\lambda=1$, remove the saddle point at infinity from the analysis. For $a_1 = 0.1$, $a_2 = -0.1$, $a_3 = 1$ and $a_4 = 0$, the saddle points have the Borel singularities
    \begin{align}
        (t_1,\dots,t_5) \approx (-0.226 + 0.423\,\rmi,\ 0.226 + 0.423\,\rmi,\ 0.581 - 0.125\,\rmi,\ -0.581 - 0.125\,\rmi,\ -0.590\,\rmi)\,,
    \end{align}
    and the Stokes constants
    \begin{align}
        K = \begin{pmatrix}
            0 & -1 & 0 & -1 & 0\\
            1 & 0 & 1 & 0 & 0\\
            0 & -1 & 0 & 0 & -1\\
            1 & 0 & 0 & 0 & -1\\
            0 & 0 & 1 & 1 & 0
        \end{pmatrix}\,,
    \end{align}
    For an illustration of the paths of the saddle points, see \cref{fig:parabolic}.

    \subsection{The Hankel function}\label{sec:Hankel}
    We illustrate an example of how Stokes constants with modulus greater than unity (in this case $K_{jl}=2$) may arise with the integral for the Hankel function of order one
    \begin{align}\label{eq:Hankel}
        \Psi(k) = \sqrt{\frac{k}{2\pi \mathrm{i} }}\int_0^\infty e^{\rmi k\left(x + 1/x\right)}\mathrm{d}x\,.
    \end{align}
    This integral equals the Hankel function of the first kind, $\Psi(k) = -\sqrt{\frac{2 \mathrm{i}}{\pi k}}H_1^{(1)}(2k)$ for $0 < \arg k < \pi$ (see DLMF 10.9.10 \cite{DLMF10E9E10}). Its exponent $f = x + 1/x$ has two saddle points, $x = -1$ and $x = 1$, with the Borel singularities $t_1 = 2\rmi$ and $t_2 = -2\rmi$. The denominator $Q = x$ stays positive on the domain, and the lift of \cref{sec:Rational}, with $P = 1 + x^2$, yields the polynomial exponent
    \begin{align}\label{eq:Hankel-lifted}
        P_{\mathrm{ext}}(x_1, x_2, x_3) = (1 + x_1^2)\,x_2 + x_3\left(x_2 x_1 - 1\right)
    \end{align}
    for the integral $\int e^{\rmi kP_{\mathrm{ext}}}$, as for the lens. Every partial derivative has degree $2$, so the reference integral has the indices $(3,3,3)$ and $8$ saddle points. Six of them fly off to infinity, and two reach the saddle points of $f$, with the Stokes constants
    \begin{align}
        K = \begin{pmatrix}
            0 & 2\\
            -2 & 0
        \end{pmatrix}\,.
    \end{align}

\begin{figure}
        \centering
        \includegraphics[width=\textwidth]{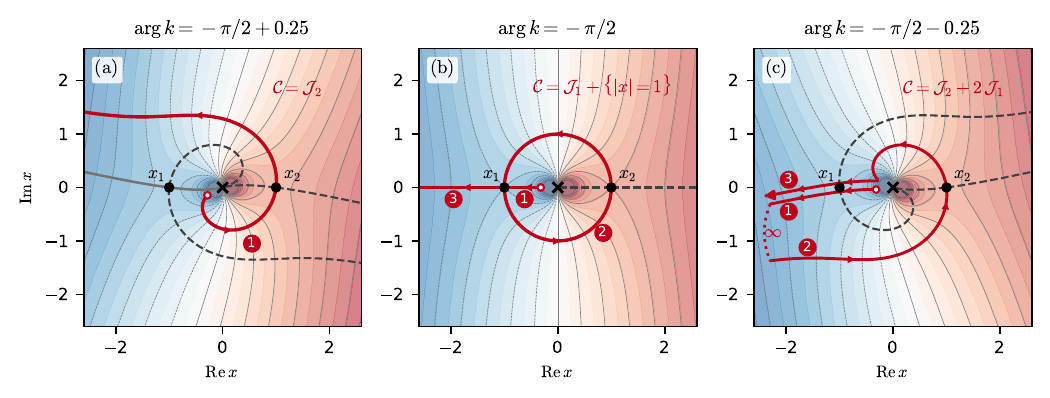}
        \caption{The Stokes transition of the Hankel integral \eqref{eq:Hankel} in the complex $x$-plane, for $|k| = 1$ and three phases of $k$ around the Stokes line $\arg k = -\pi/2$. The background shows $\mathrm{Re}[\rmi kf]$, red where the integrand grows and blue where it decays. The black dots mark the saddle points $x_1 = -1$ and $x_2 = 1$, and the cross the pole at $x = 0$. The red curves, with arrows, show the contour of integration as a sum of steepest descent manifolds, the grey curve the irrelevant steepest descent manifold of $x_1$, and the dashed curves the steepest ascent manifolds. (a) Only $x_2$ contributes. The contour leaves the pole (open circle), crosses $x_2$ upward and runs to infinity (1). (b) The steepest descent manifold of $x_2$ runs into $x_1$ along both halves of the unit circle. The contour runs from the pole to $x_1$ (1), around the unit circle anticlockwise (2) and from $x_1$ to infinity (3). (c) The saddle point $x_1$ contributes with multiplicity $2$, and $\mathcal{C} = \mathcal{J}_2 + 2\mathcal{J}_1$. The contour leaves the pole (open circle) and passes $x_1$ on its way to infinity (1). It returns from infinity through the valley of the integrand (dotted), runs along $\mathcal{J}_2$, crossing $x_2$ upward as in the left panel, and over the top back to the pole (2), and passes $x_1$ a second time on its way to infinity (3). The passes 1 and 3 both follow $\mathcal{J}_1$ and appear side by side.}\label{fig:HankelStokes}
    \end{figure}

   The Stokes constants of the Hankel function differ from the integrals in the previous examples in that they assume the value $\pm 2$. We illustrate what happens at a Stokes transition with $K_{jl}=2$ by plotting the integration contours as a function of $k$ (see \cref{fig:HankelStokes}). For $\mathrm{Im}\,k > 0$, the integral converges on the positive real axis. The integration contour only passes through the saddle point $x_2 = 1$. To continue $\Psi$ into the lower half-plane, deform the contour $\mathcal{C}$ with the valleys of the integrand. Near $x = 0$, the factor $e^{\rmi k/x}$ decays for $-\pi < \arg x - \arg k < 0$, and near infinity, the factor $e^{\rmi kx}$ decays for $0 < \arg x + \arg k < \pi$. As $\arg k$ decreases, the two valleys rotate in opposite directions, and the contour wraps around the pole at $x = 0$.

    We orient every steepest descent manifold as the continuous normalisation of its series demands. The branch of the square root in $T_0^{(j)}$, continued with $k$, fixes the direction in which $\mathcal{J}_j$ crosses $x_j$, and this direction rotates smoothly with the phase of $k$. 
    
    \Cref{fig:HankelStokes} illustrates how the contour of integration changes across the Stokes line $\arg k = -\pi/2$.  Before the line, $\mathcal{C}$ coincides with the steepest descent manifold $\mathcal{J}_2$ of $x_2$. The steepest ascent manifold of $x_1$ misses $\mathcal{C}$, and $x_1$ stays irrelevant. On the line, $\rmi kf = |k|f$, and $f = 2\cos\varphi$ stays real on the unit circle $x = e^{\rmi\varphi}$. The descent manifold of $x_2$ therefore runs into $x_1$ twice, along the upper and the lower half of the circle, and the contour becomes $\mathcal{J}_1$ plus the circle, traversed anticlockwise. Beyond the line, both halves pass $x_1$ on the same side, and the contour decomposes as
    \begin{align}
        \mathcal{C} = \mathcal{J}_2 + 2\mathcal{J}_1\,.
    \end{align}
    The relevance of $x_2$ stays $1$, and the relevance of $x_1$ jumps from $0$ to $2$ in a single Stokes transition, as the Stokes constant $|K_{21}| = 2$ requires \cite{Aniceto:2026}. On the line itself, the contour carries $\mathcal{J}_1$ once, halfway between $0$ and $2$.
    The two paths add rather than cancel because they enclose the pole. For a polynomial exponent in one variable, no pole separates the two halves of such a loop. As a consequence, when no third critical value lies on the segment between the two, the Stokes constant satisfies $|K_{jl}| \leq 1$. 

    An animation of this transition, next to the transition with the Stokes constant $1$ of the cubic exponent $x - x^3/3$, accompanies the paper at the \href{https://jfeldbrugge.github.io/Computing-Stokes-Constants-by-Homotopy/}{webpage}.

    \subsection{The mirror of \texorpdfstring{$\mathbb{CP}^2$}{CP2}}\label{sec:CP2}

    A one-dimensional integral can at most have Stokes constants $|K_{jl}| =2$, as the steepest descent manifold leaves the saddle points in two directions. For multidimensional integrals, however, the Stokes constants are not limited by $|K_{jl}| \leq 2$. As an example, consider the integral
    \begin{align}\label{eq:mirror-CP2}
        \Psi = \frac{k}{2\pi \rmi}\int e^{\rmi k f(u,v)}\mathrm{d}u\,\mathrm{d}v\,,
    \end{align}
    with the exponent
    \begin{align}
        f(u,v) = u + v + \frac{1}{uv}\,.
    \end{align}
    Its exponent, the Landau--Ginzburg mirror of the complex projective plane $\mathbb{CP}^2$ \cite{Cecotti:1993}, has three non-degenerate saddle points $\bm{x} = (u, v) = (\omega, \omega)$, with $\omega^3 = 1$, and the critical values $3\omega$ at the corners of an equilateral triangle. The Stokes data of this exponent are classical. Every pair of saddle points sees the other with a Stokes constant of magnitude $3$ \cite{Cecotti:1993, Dubrovin:1993}. 

    \begin{figure}
        \centering
        \begin{subfigure}[b]{0.47\textwidth}
            \clickanimation{CP2_anim}{10}{61}
            \caption{$\lambda = 0$ (animated)}
        \end{subfigure}
        \begin{subfigure}[b]{0.47\textwidth}
            \includegraphics[width = \linewidth]{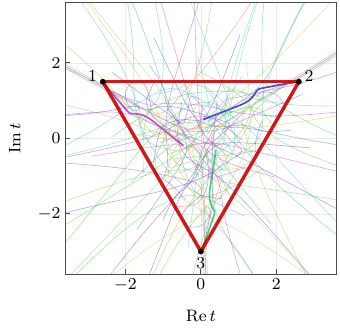}
            \caption{$\lambda = 1$}
        \end{subfigure}
        \caption{Homotopy continuation of the adjacency graph (the red edges, with widths proportional to $|K_{jl}|$) in the Borel plane of the lifted mirror of $\mathbb{CP}^2$ \eqref{eq:mirror-CP2}, with exponent $P_{\mathrm{ext}} = u + v + w + z(wuv - 1)$, from reference integral with $81$ saddle points. We use the parameter $\gamma = e^{\rmi\pi/5}$. The coloured curves trace the Borel singularities, one colour per saddle point, from $\lambda = 0$ up to the $\lambda$ of the panel, bold for the saddle points that reach the integral of interest (black dots, labelled as in the text) and thin for those that fly off to infinity (grey dots, with their edges in pale red). At $\lambda = 1$, the three remaining saddle points form a triangle with Stokes constants of magnitude $3$. For an accompanying animation, see the \href{https://jfeldbrugge.github.io/Computing-Stokes-Constants-by-Homotopy/}{webpage}.}\label{fig:CP2homotopy}
    \end{figure}

    To apply the homotopy, we lift the rational term of the exponent to a polynomial form. As in \cref{sec:Rational}, the auxiliary variable $w$ replaces the rational term, and a multiplier $z$ enforces $wuv = 1$,
    \begin{align}
        P_{\mathrm{ext}}(u,v,w,z) = u + v + w + z\left(wuv - 1\right)\,.
    \end{align}
    The variation with respect to $z$ and $w$ fixes $w = 1/(uv)$ and $z = -w$, and the remaining equations reduce to $\nabla f = \bm{0}$, with the critical value $f$. The partial derivatives of $P$ all have degree $3$, so the reference integral has the indices $(4,4,4,4)$ and $81$ saddle points. All four nontrivial indices coincide, and without the phases $c_n$ of \cref{eq:reference} the reference integral is degenerate. Along the homotopy, $78$ saddle points fly off to infinity, and the remaining three reach the saddle points of $f$. In the order of the Borel singularities $(t_1, t_2, t_3) = (-3\sqrt{3}/2 + 3\rmi/2,\ 3\sqrt{3}/2 + 3\rmi/2,\ -3\rmi)$, the homotopy yields
    \begin{align}
        K = \begin{pmatrix}
            0 & -3 & -3\\
            3 & 0 & -3\\
            3 & 3 & 0
        \end{pmatrix}\,,
    \end{align}
    in agreement with the classical result (see \cref{fig:CP2homotopy}).

\begin{figure}
        \centering
        \includegraphics[width = 0.9\textwidth]{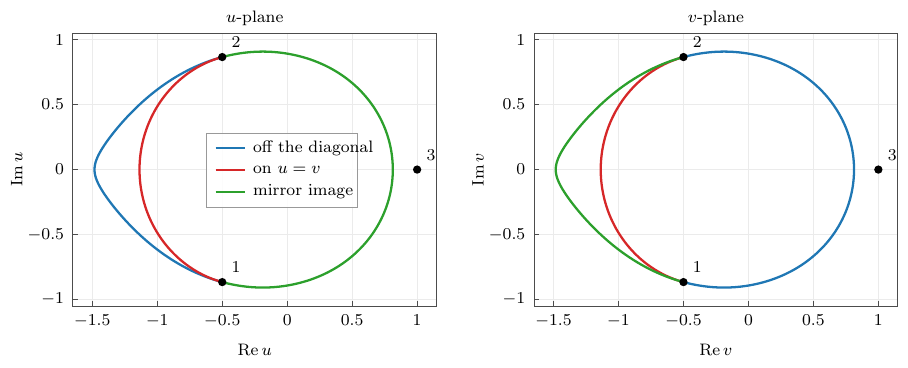}
        \caption{The three steepest descent paths from the saddle point $\bm{x}_1$ to $\bm{x}_2$ of the mirror of $\mathbb{CP}^2$ \eqref{eq:mirror-CP2}, at the phase $k > 0$, projected onto the $u$-plane (left) and the $v$-plane (right). The black dots mark the saddle points $\bm{x}_1$, $\bm{x}_2$ and $\bm{x}_3$. One path lies on the diagonal $u = v$, and the swap $u \leftrightarrow v$ exchanges the other two, and with them the two panels. In the Borel plane, all three paths map onto the single segment from $t_1$ to $t_2$. The three paths cross the ascent manifold of $\bm{x}_2$ with the same orientation and account for the Stokes constant $|K_{12}| = 3$.}\label{fig:CP2paths}
    \end{figure}

    We thus find a Stokes constant of magnitude $3$. Picard--Lefschetz theory \cite{Pham1965FormulesDP, Arnold:2012} equates $|K_{jl}|$ with the magnitude of the intersection number $\langle \mathcal{J}_j, \mathcal{K}_l\rangle$ of the descent manifold of $\bm{x}_j$ and the ascent manifold of $\bm{x}_l$, at the phase of $k$ for which the descent manifold of saddle point $\bm{x}_j$ runs into saddle point $\bm{x}_l$, that is, $k(t_l - t_j) > 0$. The two manifolds intersect along gradient flow lines from saddle point $\bm{x}_j$ to saddle point $\bm{x}_l$, each counted with its orientation. With a shooting method, we indeed find exactly three integral lines responsible for the Stokes constants $|K_{jl}|=3$ (see \cref{fig:CP2paths}). 
    
    \begin{figure}
        \centering
        \begin{subfigure}[b]{0.47\textwidth}
            \clickanimation{1DLens_anim}{10}{61}
            \caption{$\lambda = 0$ (animated)}
        \end{subfigure}
        \begin{subfigure}[b]{0.47\textwidth}
            \includegraphics[width = \linewidth]{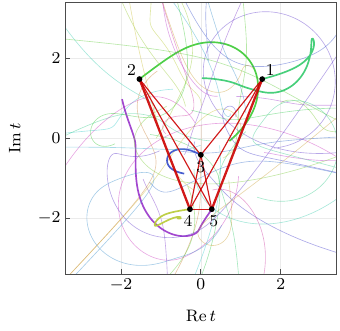}
            \caption{$\lambda = 1$}
        \end{subfigure}
        \caption{Homotopy continuation of the adjacency graph (the red edges, with widths proportional to $|K_{jl}|$) in the Borel plane of the one-dimensional Lorentzian lens \eqref{eq:1D-lens} for the parameters $y=1$ and $\beta=1$. We use parameter $\gamma = e^{\rmi\pi/5}$. The coloured curves trace the Borel singularities, one colour per saddle point, from $\lambda = 0$ up to the $\lambda$ of the panel, bold for the saddle points that reach the integral of interest (black dots, labelled as in the text) and thin for those that fly off to infinity (grey dots, with their edges in pale red). For an accompanying animation, see the \href{https://jfeldbrugge.github.io/Computing-Stokes-Constants-by-Homotopy/}{webpage}.}\label{fig:1DLens}
    \end{figure}

    \subsection{Rational lens}\label{sec:lens}
    Consider the Kirchhoff--Fresnel integral for a one-dimensional Lorentzian lens
    \begin{align}
        \Psi(y) = \sqrt{\frac{k}{2\pi \rmi} }\int e^{\rmi k f(x, y)}\mathrm{d}x\,,
    \end{align}
   with the exponent
    \begin{align}\label{eq:1D-lens}
        f(x, y) &= \frac{(x - y)^2}{2}+ \frac{\beta}{1+x^2}\,.
    \end{align}
    The integral has five saddle points. We can rewrite this integral as the three-dimensional integral
    \begin{align}
        \Psi(y)
        &= \sqrt{\frac{k}{2\pi \rmi}}\,\frac{k}{2\pi} \int  Q(x_1)\, e^{\rmi k\, \left[ P(x_1)x_2+ x_3\left(x_2 Q(x_1) - 1\right)\right]}\mathrm{d}x_1\mathrm{d}x_2\mathrm{d}x_3\,,
    \end{align}
    with exponent $P(x) = 2 \beta +\left(1+x^2\right) (x-y)^2$ and $Q(x) = 2(1+x^2)$.
    The reference integral has the indices $(m_1,m_2,m_3) = (5, 5, 4)$. At $\lambda=0$, the homotopy starts from $48$ saddle points. As we reach $\lambda=1$, only $5$ saddle points remain at finite location, yielding the adjacency graph (see \cref{fig:1DLens}). For $y = \beta = 1$, the saddle points have the Borel singularities $t_j = -\rmi f(x_j)$,
    \begin{align}
        (t_1,\dots,t_5) \approx (1.538 + 1.484\,\rmi,\ -1.538 + 1.484\,\rmi,\ -0.416\,\rmi,\ -0.274 - 1.776\,\rmi,\ 0.274 - 1.776\,\rmi)\,,
    \end{align}
    and the Stokes constants
    \begin{align}
        K = \begin{pmatrix}
            0 & 0 & 1 & 1 & 2\\
            0 & 0 & 1 & -2 & -1\\
            -1 & -1 & 0 & 1 & 1\\
            -1 & 2 & -1 & 0 & 1\\
            -2 & 1 & -1 & -1 & 0
        \end{pmatrix}\,.
    \end{align}

    \begin{figure}
        \centering
        \begin{subfigure}[b]{0.47\textwidth}
            \clickanimation{2DLens_anim}{5}{31}
            \caption{$\lambda = 0$ (animated)}
        \end{subfigure}
        \begin{subfigure}[b]{0.47\textwidth}
            \includegraphics[width = \linewidth]{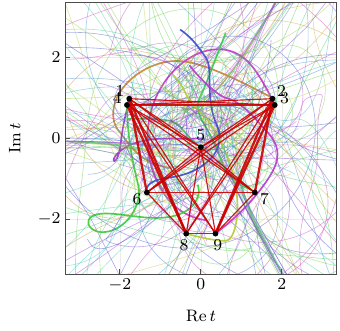}
            \caption{$\lambda = 1$}
        \end{subfigure}
        \caption{Homotopy continuation of the adjacency graph (the red edges, with widths proportional to $|K_{jl}|$) in the Borel plane of the two-dimensional Lorentzian lens for the parameters $\bm{y}=(1,1)$ and $\beta=1$. We use parameter $\gamma = e^{\rmi\pi/5}$. The coloured curves trace the Borel singularities, one colour per saddle point, from $\lambda = 0$ up to the $\lambda$ of the panel, bold for the saddle points that reach the integral of interest (black dots, labelled as in the text) and thin for those that fly off to infinity (grey dots, with their edges in pale red). For an accompanying animation, see the \href{https://jfeldbrugge.github.io/Computing-Stokes-Constants-by-Homotopy/}{webpage}.}\label{fig:2DLens}
    \end{figure}

    For the 2D Lorentzian lens
    \begin{align}
        \Psi(\bm{y}) = \frac{k}{2\pi \rmi} \int e^{\rmi k f(\bm{x}, \bm{y})}\mathrm{d}^2\bm{x}\,,
    \end{align}
    with the exponent
    \begin{align}
        f(\bm{x}, \bm{y}) = \frac{(\bm{x}-\bm{y})^2}{2} + \frac{\beta}{1+x_1^2 + 2 x_2^2}\,,
    \end{align}
    where $\bm{x}=(x_1,x_2)$ and $\bm{y}=(y_1,y_2)$, the integral has $9$ saddle points. The lift to the polynomial exponent includes four variables. The reference integral has the indices $(m_1,m_2,m_3,m_4) = (5, 5, 5, 4)$ and $192$ saddle points. As we approach $\lambda=1$, all but $9$ saddle points move to infinity (see \cref{fig:2DLens}). For $\bm{y} = (1,1)$ and $\beta = 1$, the saddle points have the Borel singularities
    \begin{align}
        (t_1,\dots,t_9) \approx (&-1.768 + 0.979\,\rmi,\ 1.768 + 0.979\,\rmi,\ 1.825 + 0.823\,\rmi,\ -1.825 + 0.823\,\rmi,\ -0.221\,\rmi,\nonumber\\
        &-1.333 - 1.338\,\rmi,\ 1.333 - 1.338\,\rmi,\ -0.362 - 2.353\,\rmi,\ 0.362 - 2.353\,\rmi)\,,
    \end{align}
    and the Stokes constants
    \begin{align}
        K = \begin{pmatrix}
             0 &  0 & -1 & -1 &  1 & -2 & -1 & -2 & -1\\
             0 &  0 &  1 &  1 &  1 &  1 &  2 &  1 &  2\\
             1 & -1 &  0 & -2 & -1 & -1 &  0 & -1 & -2\\
             1 & -1 &  2 &  0 & -1 &  0 &  1 &  2 &  1\\
            -1 & -1 &  1 &  1 &  0 &  1 &  1 &  1 &  1\\
             2 & -1 &  1 &  0 & -1 &  0 &  1 &  1 &  0\\
             1 & -2 &  0 & -1 & -1 & -1 &  0 &  0 & -1\\
             2 & -1 &  1 & -2 & -1 & -1 &  0 &  0 & -1\\
             1 & -2 &  2 & -1 & -1 &  0 &  1 &  1 &  0
        \end{pmatrix}\,.
    \end{align}
    Of the $36$ pairs of saddle points, $31$ are adjacent, and $7$ of these have Stokes constants $\pm 2$.

    \section{Conclusion}\label{sec:Conclusion}
    Adjacency relations and Stokes constants of integrals with saddles are of central importance to the analysis and evaluation of integrals and the associated study of their resurgence properties. The Stokes constants describe a network of relations among the saddle points, displayed as the adjacency graph, which capture the integral's analytic structure. The Stokes constants indicate how the divergent tails of the asymptotic expansions of the integrals  interrelate with each other through resurgence relations.

    Traditionally, the Stokes constants for multidimensional integrals are evaluated from the asymptotic series with hyperasymptotic \cite{Daalhuis:1999} and Borel-Pad\'e methods \cite{Aniceto:2018bis}. However, this method may become impractical for higher-dimensional integrals and integrals with many saddle points, as the cost of the exact evaluation of the coefficients of the asymptotic series rapidly grows for the late terms. 
    
    In this paper, we have developed a new efficient method to compute the Stokes constant of the exponential integral $\int e^{\mathrm{i} k f(\bm{x})}\mathrm{d}\bm{x}$ with polynomial and rational exponents that does not require the evaluation of the asymptotic series. The Stokes constants encode the analytic structure of the integral, not just its asymptotic expansion. Starting from a reference integral with known adjacency relations, we construct a homotopy to the target integral. In the continuous deformation, we update the Stokes constants when three critical values are collinear in the complex plane, undergoing a higher-order Stokes phenomenon. We have implemented the method in a Julia package and demonstrate the method with a set of examples, ranging from the diffraction integral of the swallowtail catastrophe to a two-dimensional rational lens model studied in wave optics. The examples are validated with methods based on the asymptotic series. When combined with the South-East rule \cite{Aniceto:2026}, Borel resummation methods resum the asymptotic series with super-exponential precision. We hope that the homotopy method in combination with the South-East rule \cite{Aniceto:2026} will enable the resurgence analysis of a wide range of physical systems.

    While we focus in this paper on integrals with polynomial and rational exponents, the homotopy methods based on higher-order Stokes phenomena generalise beyond this domain. In the future, we plan to explore more general integrals including multidimensional integrals over bounded domains and integrals with an infinite set saddle points. Moreover, we plan to extend the homotopy method to path integrals, where the evaluation of the Stokes constants through the asymptotic series particularly expensive. 

    \appendix
    \section{The higher-order Stokes phenomena update rule}\label{app:HOSorigin}
    Even though higher-order Stokes phenomenon itself is well documented \cite{Howls:2004, Howls:2025}, we here provide a derivation of the updating rule \eqref{eq:HOS}. The derivation is based on the analysis of the higher-order Stokes phenomenon by Howls, Langman and Olde Daalhuis \cite{Howls:2004}.
    
    The updating rule for the Stokes constants \cref{eq:HOS} in higher-order Stokes transitions follows directly from the exact remainder of the partial sum of the asymptotic series \textcolor{blue}{\eqref{eq:series}} \cite{Berry:1991, Howls:2004}. Writing
    \begin{align}
        T^{(j)}(k) &= e^{-\rmi k f(\bm{x}_j)}\Psi^{(j)}(k)\\
        &\sim\, \sum_{m=0}^\infty T_m^{(j)} k^{-m}\,.
    \end{align}
    and truncating after $M$ terms, we obtain the identity
    \begin{align}
        T^{(j)}(k) = \sum_{m=0}^{M-1}\frac{T_m^{(j)}}{k^m} + \frac{1}{2\pi\rmi}\sum_{l} \frac{K_{jl}}{(kF_{jl})^M} \int_0^\infty \frac{v^{M-1}e^{-v}}{1 - v/(kF_{jl})}\, T^{(l)}\!\left(\frac{v}{F_{jl}}\right)\mathrm{d}v\,.\label{eq:remainder}
    \end{align}
    Expanding the denominator in powers of $v/(kF_{jl})$ reproduces the late terms \eqref{eq:resurgence}. The remainder of $\bm{x}_j$ thus contains the complete contributions of its adjacent saddle points, evaluated at the rescaled parameter $v/F_{jl}$.

    Let $\bm{x}_p$ be adjacent to $\bm{x}_j$ and $\bm{x}_l$. Apply \cref{eq:remainder}, truncated after $M'$ terms, to the factor $T^{(p)}(v/F_{jp})$ inside the remainder of $\bm{x}_j$. The term that runs from $\bm{x}_j$ through $\bm{x}_p$ to $\bm{x}_l$ reads
    \begin{align}
        R_{jpl}(k) = \frac{K_{jp}K_{pl}}{(2\pi\rmi)^2}\int_0^\infty \frac{v^{M-1}e^{-v}\,\mathrm{d}v}{(kF_{jp})^M\left(1 - v/(kF_{jp})\right)}\left(\frac{F_{jp}}{vF_{pl}}\right)^{M'}\int_0^\infty \frac{w^{M'-1}e^{-w}}{1 - wF_{jp}/(vF_{pl})}\, T^{(l)}\!\left(\frac{w}{F_{pl}}\right)\mathrm{d}w\,.\label{eq:R2}
    \end{align}
    The inner integrand has a simple pole at $w = vF_{pl}/F_{jp}$. For $v > 0$, the pole lies on the path of integration exactly when $F_{pl}/F_{jp}$ is real and positive, that is, when the critical values of $\bm{x}_j$, $\bm{x}_p$ and $\bm{x}_l$ lie on a line, with $\bm{x}_p$ between the outer two. This collinearity defines the higher-order Stokes phenomenon. Away from it, the pole lies off the path. It lies below the positive real axis when the critical value of $\bm{x}_p$ lies to the left of the directed segment from $\bm{x}_j$ to $\bm{x}_l$, where $\mathrm{Im}(F_{pl}/F_{jp}) < 0$, and above it when the critical value lies to the right.

    \begin{figure}
        \centering
        \begin{subfigure}[b]{0.34\textwidth}
            \centering
            \includegraphics[width = \linewidth]{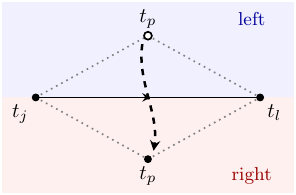}
            \caption{Borel plane}
        \end{subfigure}
        \hfill
        \begin{subfigure}[b]{0.3\textwidth}
            \centering
            \includegraphics[width = \linewidth]{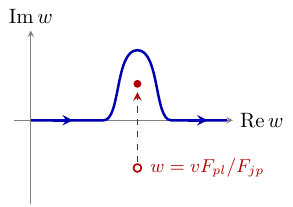}
            \caption{Inner integration path}
        \end{subfigure}
        \hfill
        \begin{subfigure}[b]{0.3\textwidth}
            \centering
            \includegraphics[width = \linewidth]{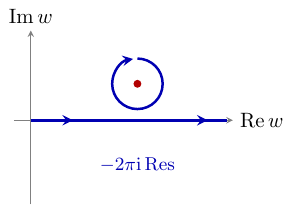}
            \caption{Real axis plus residue}
        \end{subfigure}
        \caption{Geometry of the higher-order Stokes phenomenon. (a) The Borel singularity $t_p$ of the saddle point $\bm{x}_p$ crosses the directed segment from $t_j$ to $t_l$ from its left (open dot) to its right (filled dot), and the dotted lines mark the separations $F_{jp}$ and $F_{pl}$. (b) The pole $w = vF_{pl}/F_{jp}$ of the inner integral in \cref{eq:R2} then moves from below the positive real axis to above it (dashed arrow), and the analytic continuation bends the path of integration over the pole. (c) The bent path equals the real axis plus a clockwise loop around the pole, which contributes $-2\pi\rmi$ times the residue and raises $K_{jl}$ by $K_{jp}K_{pl}$.}
        \label{fig:HOSgeometry}
    \end{figure}

    Follow the critical value of $\bm{x}_p$ across the segment from left to right. The pole then crosses the path from below, as \cref{fig:HOSgeometry} shows. To continue \cref{eq:R2} analytically, deform the path so that it keeps passing above the pole. The continued integral then equals the integral along the real axis minus $2\pi\rmi$ times the residue. The residue removes the inner integral,
    \begin{align}
        -2\pi\rmi\,\underset{w = vF_{pl}/F_{jp}}{\mathrm{Res}}\left[\left(\frac{F_{jp}}{vF_{pl}}\right)^{M'}\frac{w^{M'-1}e^{-w}}{1 - wF_{jp}/(vF_{pl})}\, T^{(l)}\!\left(\frac{w}{F_{pl}}\right)\right] = 2\pi\rmi\,e^{-vF_{pl}/F_{jp}}\, T^{(l)}\!\left(\frac{v}{F_{jp}}\right),
    \end{align}
    and the truncation $M'$ drops out. With $F_{jp} + F_{pl} = F_{jl}$, the substitution $u = vF_{jl}/F_{jp}$, real and positive at the crossing, turns the residue term into
    \begin{align}
        \frac{1}{2\pi\rmi}\,\frac{K_{jp}K_{pl}}{(kF_{jl})^M}\int_0^\infty \frac{u^{M-1}e^{-u}}{1 - u/(kF_{jl})}\, T^{(l)}\!\left(\frac{u}{F_{jl}}\right)\mathrm{d}u\,.
    \end{align}
    This is exactly the term of \cref{eq:remainder} for the pair $(j,l)$, with $K_{jp}K_{pl}$ in place of $K_{jl}$. After the crossing, the series of $\bm{x}_j$ therefore sees the singularity of $\bm{x}_l$ with the Stokes constant $K_{jl} + K_{jp}K_{pl}$. A crossing from right to left moves the pole the other way and flips the sign, which yields \cref{eq:HOS}.

    The derivation explains the three features of the rule. 
    First, only at collinearity is the pole placed on the path, so nothing happens away from the higher-order Stokes phenomenon. (Recent work \cite{Howls:2025} examines how the higher-order Stokes phenomenon is smoothed when \eqref{eq:R2} is approximated. The exact expression \eqref{eq:R2} changes only at collinearity.)  
    Second, the residue carries the product of the two Stokes constants along the path $\bm{x}_j \to \bm{x}_p \to \bm{x}_l$, so the rule acts only when the inner saddle point is adjacent to both outer ones.  
    Third, the residue adds to the remainder rather than replacing it, so the new Stokes constant is the old one plus the product. An existing adjacency can grow, shrink or vanish, and Stokes constants of magnitude two and more arise.

    \dataccess{The computations of this paper use two Julia packages: HomotopyResurgence.jl \cite{Feldbrugge:2026HomotopyResurgence} (\url{https://github.com/jfeldbrugge/HomotopyResurgence.jl}), which implements the homotopy continuation of the Stokes constants, and IntegralResurgence.jl \cite{Feldbrugge:2026IntegralResurgence}, which evaluates the Stokes constants from the Gauss--Manin system \cite{Crew:2026}. Animations of the homotopies accompany the paper at \url{https://jfeldbrugge.github.io/Computing-Stokes-Constants-by-Homotopy/}.}

    \aiuse{We used Claude Opus 5.5 to assist with presentation and drafting, figure preparation, and numerical computations and cross-checks. The authors checked all output and take responsibility for every mathematical claim and result.}

    \aucontribute{J.F. conceived the study and in collaboration with I.A. \& C.J.H.\ developed the resurgent analysis and the higher-order Stokes phenomenon. J.F.\ developed the homotopy method, wrote the software and carried out the numerical computations, and prepared the figures and animations. All authors analysed the examples, wrote and revised the manuscript, gave final approval for publication and agree to be held accountable for the work performed therein.}

    \competing{We declare we have no competing interests.}

    \funding{J.F.\ is supported by a Postdoctoral Fellowship at National Taiwan University funded by the National Science and Technology Council (NSTC) 114-2923-M-002-011-MY5 Max Planck-IAS-NTU Center for Particle Physics, Cosmology and Geometry.}

    \ack{We thank Samuel Crew and Adri Olde Daalhuis for many illuminating discussions.}

    \bibliographystyle{RS}
    \bibliography{library}

\end{document}